\pdfoutput=1
\documentclass[sigconf, 10pt, nonacm]{acmart}
\AtBeginDocument{%
  }

\setcopyright{none}
\usepackage{subcaption}
\usepackage{graphicx}
\usepackage{algorithm}
\usepackage{algpseudocode}
\usepackage{booktabs}
\usepackage{multirow}
\usepackage{amsmath}

\newcommand{\sys}{InHeart}

\begin{document}

\title{Exploring  3D Cardiac Anatomy Reconstruction from Smartphone Inertial Sensing}

\author{Lei Wang}
\email{wanglei@suda.edu.cn}
\affiliation{%
  \institution{Soochow University}
  \city{Suzhou}
  \state{Jiangsu}
  \country{China}}

\author{Guodong Liu}
\email{EricLiu@smail.nju.edu.cn}
\affiliation{%
  \institution{Nanjing University}
  \city{Nanjing}
  \state{Jiangsu}
  \country{China}
}

\author{Yuanjing Luo}
\email{yuanjingluo@smail.nju.edu.cn}
\affiliation{%
  \institution{Nanjing University}
  \city{Nanjing}
  \state{Jiangsu}
  \country{China}
}

\author{Haipeng Dai}
\email{haipengdai@nju.edu.cn}
\affiliation{%
  \institution{Nanjing University}
  \city{Nanjing}
  \state{Jiangsu}
  \country{China}
}

\author{Wei Wang}
\email{ww@nju.edu.cn}
\affiliation{%
  \institution{Nanjing University}
  \city{Nanjing}
  \state{Jiangsu}
  \country{China}
}

\author{Weichun Qian}
\email{qianweichun@njmu.edu.cn}
\affiliation{%
  \department{Department of Cardiology}
  \institution{Nanjing First Hospital, Nanjing Medical University}
  \city{Nanjing}
  \state{Jiangsu}
  \country{China}
}

\author{He Huang}
\email{huangh@suda.edu.cn}
\affiliation{%
  \institution{Soochow University}
  \city{Suzhou}
  \state{Jiangsu}
  \country{China}}

\renewcommand{\shortauthors}{Wang et al.}

\begin{abstract}

Accurate assessment of cardiac structure is essential for diagnosing and managing cardiovascular diseases, yet it typically relies on computed tomography (CT), magnetic resonance imaging (MRI), or echocardiography performed in specialized clinical facilities, limiting frequent and timely assessment in home and resource-limited settings. Smartphones provide an accessible sensing platform, but existing studies have largely focused on physiological and temporal cardiac information rather than cardiac anatomy. In this paper, we present \sys{}, to our knowledge the first system to reconstruct personalized 3D cardiac anatomy from smartphone inertial signals, extending mobile cardiac sensing from physiological monitoring toward structural assessment. To this end, \sys{} first learns compact CT-derived cardiac shape spaces using Hierarchical Implicit Atlas (HIA) models, and then maps dual-position accelerometer and gyroscope signals into these spaces using dual-stream waveform encoders. Evaluated on 160 paired cardiac CT and inertial-signal cases, \sys{} achieves a Dice Similarity Coefficient (DSC) above 0.92 in the intra-subject setting and 0.61 in the cross-subject setting, demonstrating the feasibility of 3D cardiac anatomy reconstruction from smartphone inertial sensing.
\end{abstract}

\maketitle

\vspace{-0.1in}
\section{INTRODUCTION}

Cardiovascular diseases (CVDs) are currently the leading cause of death worldwide~\cite{roth2017global}. 
According to the World Health Organization, an estimated 19.8 million people died from CVDs in 2022, accounting for approximately 32\% of all global deaths~\cite{who2021cardiovascular}. 
Accurate assessment of cardiac structure is essential for the diagnosis and management of many cardiovascular conditions, and is typically performed using medical imaging modalities such as cardiac CT, MRI, and echocardiography \cite{counseller2023recent, tee2013imaging,captur2016cardiac}. 
These modalities provide detailed anatomical information of the heart, but rely on costly and specialized equipment. As a result, access to medical imaging remains highly limited, with an estimated 4.5 billion people worldwide lacking access to basic imaging services~\cite{who2021cardiovascular}. Moreover, such examinations are typically performed in hospitals or specialized clinical facilities, making frequent or timely assessment difficult in home and resource-limited settings.

\begin{figure}[t]
  \centering
  \includegraphics[width=0.75\linewidth]{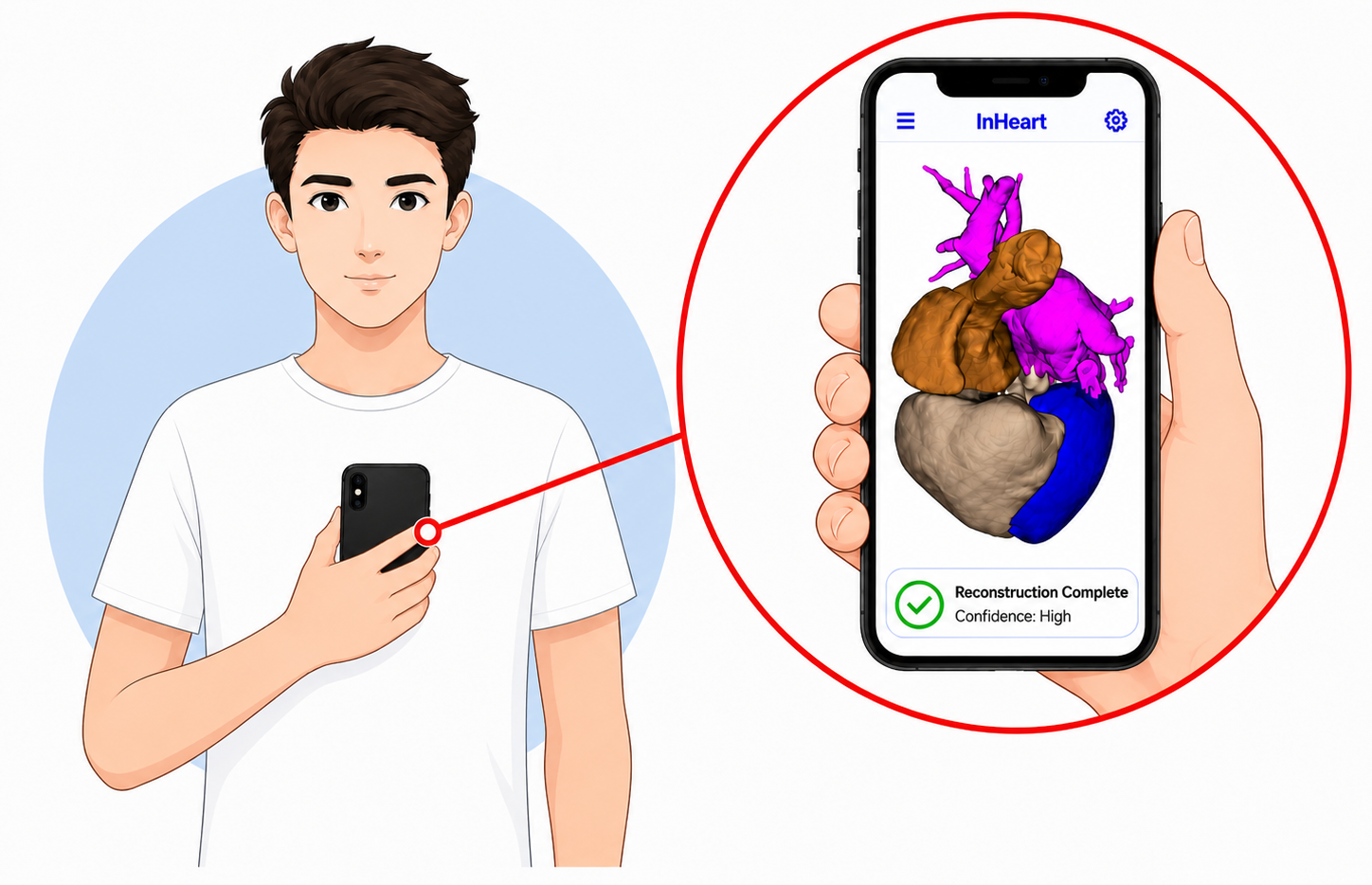}
 \vspace{-0.1in}
\caption{\sys{} for portable 3D cardiac assessment.}
  \label{fig:scenarios_overview}
  \vspace{-0.2in}
\end{figure}

In recent years, the widespread adoption of smartphones and the increasing capability of their built-in sensors have made them a promising platform for accessible cardiac sensing. 
Existing studies have explored multiple sensing modalities for smartphone-based cardiac monitoring, including ultrasonic cardiac sensing~\cite{michal2024preliminary,garg2025dopfone,qian2018acousticcardiogram}, PPG-based heart-rate monitoring~\cite{liao2026passive}, and inertial sensing for ECG reconstruction~\cite{wang2023knowing} and heart-rate estimation~\cite{wang2018unlock}.
These studies demonstrate that commodity smartphones can capture physiologically meaningful cardiac signals and provide a practical basis for preliminary cardiac assessment.

However, existing smartphone-based cardiac sensing has largely focused on physiological and temporal cardiac measurements, while the anatomical structure of the heart remains largely unexplored.
In this paper, we present \sys{}, a smartphone-based system that explores the feasibility of reconstructing personalized 3D cardiac anatomy from inertial signals, extending mobile cardiac sensing from physiological monitoring toward structural assessment, as illustrated in Fig.~\ref{fig:scenarios_overview}.
The key insight behind \sys{} is that cardiac-induced mechanical vibrations  are not only indicators of physiological activity, but also carry structural  signatures of the underlying heart. Variations in chamber geometry, myocardial  morphology, and valve structures affect how cardiac motion is generated and  propagated to the body surface. 
By learning the mapping from these  low-dimensional inertial observations to a constrained cardiac shape space, \sys{} reconstructs personalized 3D cardiac anatomy, providing a geometric basis for clinically relevant structural measurements that are routinely assessed using cardiac CT and MRI.
We envision \sys{} as a lightweight tool for portable cardiac structural assessment. Its reconstructed 3D anatomy provides a geometric basis for deriving clinically relevant structural features, such as chamber size, chamber volume, and relative chamber morphology, which are routinely examined in cardiac imaging. 
Such capability could complement conventional medical imaging and provide an accessible first-stage assessment before further clinical examination.

Although promising, reconstructing 3D cardiac structures from inertial signals is fundamentally a cross-modal ill-posed inverse problem that presents three core challenges.

The first challenge is the extreme information compression ratio. The raw input dimensionality is extremely low (hundreds-of-hertz level) while the output space is the ten-organ 3D structure on a $32^3$ or $64^3$ voxel grid with tens of thousands of effective degrees of freedom. This two-order-of-magnitude dimension gap means that the mapping space is highly underdetermined.
Our solution introduces a two-stage architecture: we first learn a compact 128-dimensional latent manifold from CT data as a ``shape bottleneck,'' reducing the reconstruction problem to a latent-space regression problem and compressing the output degrees of freedom from tens of thousands to 128, significantly mitigating underdetermination.

The second challenge is the highly nonlinear physical mapping. From its origin inside the heart to reception by the smartphone sensor, the inertial signal traverses a six-stage physical chain: myocardial contraction $\rightarrow$ valve vibration $\rightarrow$ blood acceleration $\rightarrow$ tissue propagation $\rightarrow$ skin vibration $\rightarrow$ sensor coupling. 
Every stage introduces nonlinear transformation and energy attenuation, making the functional relationship between the observed signal and the source structure extraordinarily complex and resistant to analytical physical modeling. 
Our solution is data-driven: residual convolutional networks extract multi-scale waveform features, Transformer self-attention captures long-range temporal dependencies of critical events such as S1 and S2 (One cardiac cycle extends from S1, marking the onset of ventricular systole with atrioventricular valve closure, to S2, marking the onset of ventricular diastole with aortic and pulmonary valve closure), and attention pooling adaptively selects the most informative time segments, thereby learning this complex nonlinear mapping without explicit physical models.

The third challenge is large-scale inter-subject anatomical variation. Human cardiac anatomy exhibits extreme inter-individual variability---normal adult left ventricular end-diastolic volume can range from 60 to 200 mL, myocardial thickness from 6 to 15 mm, and pathological states (e.g., dilated cardiomyopathy, hypertrophic cardiomyopathy) further amplify this range. The model must simultaneously achieve subject-specific fidelity and cross-subject generalization: over-emphasizing generalization collapses reconstruction to an ``average heart'', while over-emphasizing specificity causes catastrophic degradation on unseen subjects. Our solution operates at two levels: In the HIA model, hierarchical latent representations encode both global shape and organ-specific variation, with template hard selection establishing a discrete shape prototype space. In the waveform encoder, we learn independent position weights for different organs, enabling adaptive fusion that fully exploits the spatial complementarity of different capture positions.

In summary, our main contributions are:

$\bullet$ We propose \sys{}, to our knowledge the first system to reconstruct personalized 3D cardiac anatomy from smartphone inertial signals, extending mobile cardiac sensing from physiological monitoring toward structural assessment.

$\bullet$ We address the challenge of mapping low-dimensional inertial signals to high-dimensional cardiac structures by: (1) encoding 3D anatomy into compact implicit representations for  information compression, (2) using multi-scale feature transformations to capture nonlinear signal-to-structure mappings, and (3) combining template selection and deformation to accommodate inter-subject anatomical variations.

$\bullet$ We construct the largest paired inertial-signal and cardiac CT dataset to date and conduct extensive evaluations on it. In both non-cross-subject and cross-subject settings, our system achieves DSCs of up to 0.92 and 0.61, respectively, while cross-subject performance improves consistently with increasing training data, validating the effectiveness and scalability of our approach.

\vspace{-0.1in}
\section{RELATED WORK}

\subsection{Mobile and Wearable Cardiac Sensing}

Transforming smartphones into medical sensing devices has been an active research direction. Prior studies have demonstrated heart rate and cardiovascular monitoring using smartphone cameras~\cite{liao2026passive}, seismocardiography (SCG)~\cite{landreani2016beat}, and combined SCG/gyrocardiography~\cite{iftikhar2018multiclass}, while wearable SCG has also been explored for clinical assessment~\cite{inan2018novel}. These works primarily extract 1D physiological parameters or perform disease classification.
Recent works  explore cardiac sensing with commodity earbuds. APG~\cite{bui2023apg} and Asclepius~\cite{chen2024asclepius} repurpose earphones for heart-rate monitoring and remote cardiac auscultation, while EarCardio~\cite{fu2026earcardio} leverages earbud IMUs to reconstruct fine-grained SCG signals. Meanwhile, smartphone acoustic sensing has enabled diverse applications such as gesture tracking and biometric authentication~\cite{wang2016device, lu2018lippass, zhou2021robust, chen2019echoface}.
Despite these advances, existing systems remain focused on physiological parameter estimation or classification. In contrast, \textbf{\sys{} is the first to reconstruct 3D cardiac structures from smartphone sensor signals}, opening a new paradigm of mobile organ imaging.

\begin{figure}[t]
  \centering
  \includegraphics[width=0.9\linewidth]{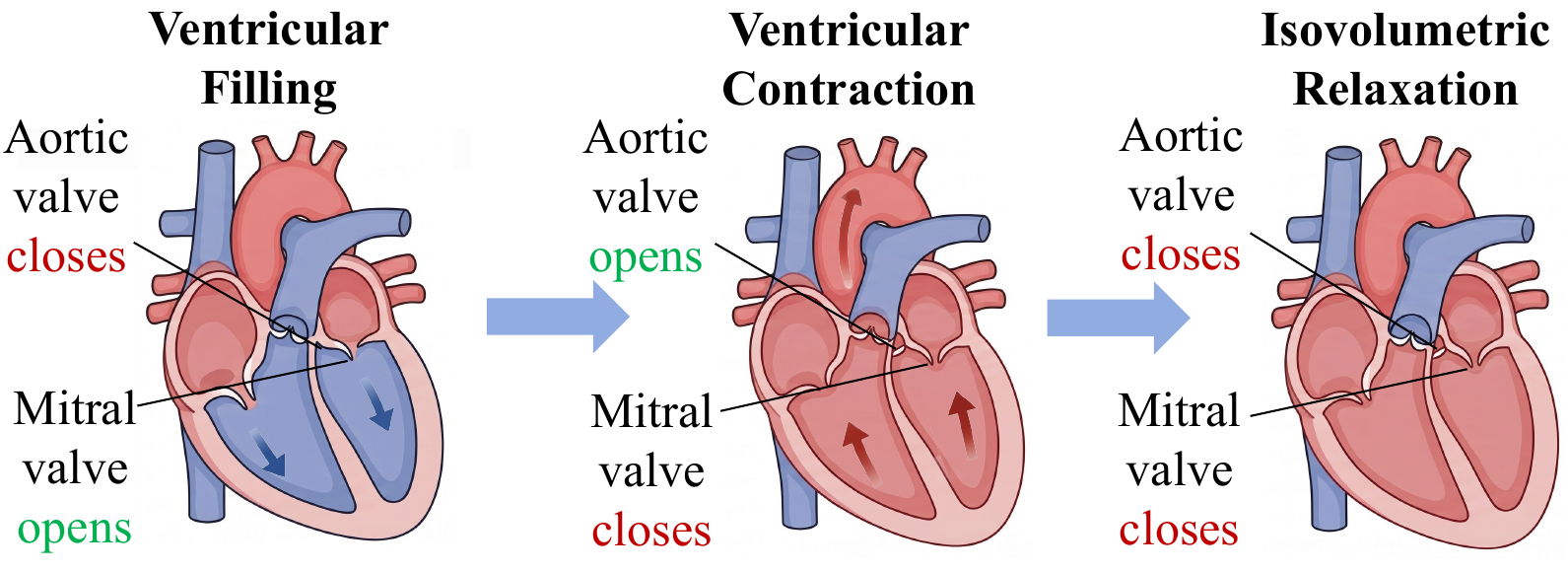}
\caption{Cardiac activity in one heartbeat cycle.}
  \label{fig:heartcycle}
  \vspace{-0.2in}
\end{figure}

\vspace{-0.1in}
\subsection{Audio-Driven 3D Structure Modeling}

Recovering geometric structure from acoustic signals has recently emerged as a promising direction. Speech2Face~\cite{oh2019speech2face} demonstrated that speech encodes information about facial anatomy, followed by works on speech-to-3D-face reconstruction~\cite{ye2023geneface, flynn2026edityourself} and acoustic 3D object reconstruction~\cite{jin2024diffsound, pang2026vibraverse}. However, these methods primarily exploit the relationship between speech and vocal-tract or facial geometry. 
In contrast, \sys{} infers cardiac structures from mechanically induced vibrations transmitted through biological tissues, involving ten spatially interleaved anatomical structures and a fundamentally different sensing mechanism.

\subsection{Implicit Neural Representations for Medical Imaging}

Implicit neural representations provide continuous and compact representations for 3D shape reconstruction~\cite{wu2016learning, park2019deepsdf, mescheder2019occupancy, mildenhall2020nerf, yang2024generating, yang2022implicitatlas}. Recent cardiac studies have applied Implicit neural representations (INRs) to reconstruct heart chambers from sparse cardiac magnetic resonance (CMR) slices~\cite{yang2022implicitatlas, muffoletto2024neural}, establish standardized implicit cardiac coordinates~\cite{muffoletto2026neural}, and recover high-resolution cardiac shapes from CMR segmentations~\cite{sander2023reconstruction}. However, these approaches still rely on medical images as input, following a 2.5D/3D-to-3D paradigm. \sys{} instead performs \textbf{1D-to-3D cross-modal reconstruction}, mapping non-imaging SCG waveforms directly to 3D cardiac structures.

\section{BACKGROUND}

\subsection{Cardiac Mechanical Activity}
\label{sec:cardiac_mechanics}
As illustrated in Fig. \ref{fig:heartcycle}, a cardiac cycle involves ventricular contraction  and relaxation, valve opening and closure, and blood ejection and filling.  These activities generate mechanical motions that propagate through surrounding  tissues to the chest wall. The resulting responses depend on the underlying  cardiac anatomy. Variations in chamber geometry, myocardial morphology, valve  structure, and their spatial arrangement affect how cardiac motion is generated  and transmitted. Consequently, different cardiac anatomies can produce different  mechanical patterns at the body surface.

\subsection{Cardiac Inertial Sensing with Smartphones}
\label{sec:inertial_sensing}

\begin{figure}[t]
  \centering
  \includegraphics[width=1\linewidth]{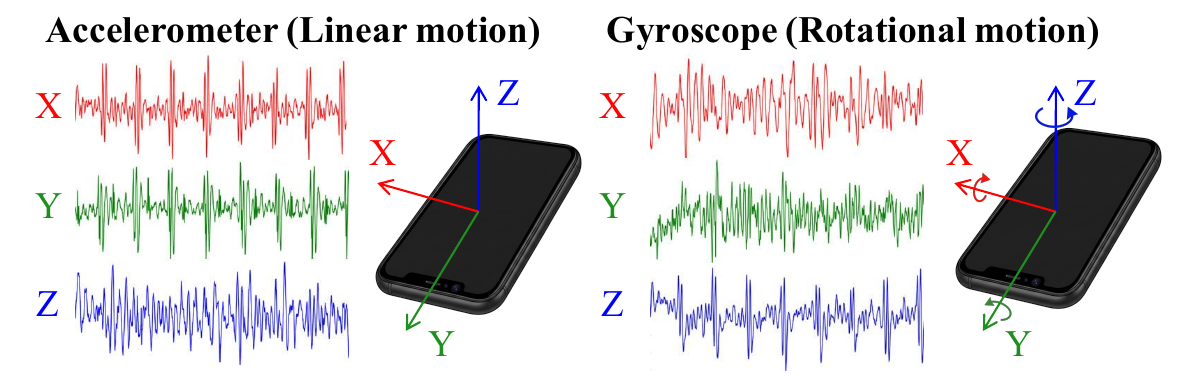}
\caption{Waveforms of 6-axis cardiac inertial signals.}
  \label{fig:inertial}
  \vspace{-0.2in}
\end{figure}

Modern smartphones integrate accelerometers and gyroscopes that can capture
subtle body-surface motion. When a smartphone is placed on the chest, the
accelerometer measures linear motion induced by cardiac activity, while the gyroscope captures the corresponding rotational motion. As shown in
Fig. \ref{fig:inertial}, the two sensing modalities provide complementary observations of the same underlying cardiac mechanical activity.
The measured inertial signals are also location dependent. Different chest locations have different mechanical coupling with the underlying cardiac structures. For example, signals collected near the aortic region are more sensitive to activities associated with the aortic valve and left-ventricular outflow tract, whereas signals near the cardiac apex contain stronger responses from ventricular and mitral-valve activities. \sys{} therefore collects accelerometer and gyroscope signals from two cardiac sensing locations to obtain spatially complementary observations.

\subsection{Intuition of Reconstructing 3D Cardiac Anatomy from Inertial Signals}
\label{sec:reconstruction_intuition}

Our key intuition is that cardiac anatomy modulates the mechanical patterns
observed at the body surface. We conceptually model the inertial signal
measured at sensing position $p$ as
\begin{equation}
    \mathbf{x}_{p}(t)
    =
    \mathcal{H}_{p}\big(\mathbf{s}, \mathbf{e}(t)\big)
    +
    \mathbf{n}_{p}(t),
\end{equation}
where $\mathbf{s}$ denotes the 3D cardiac anatomy, $\mathbf{e}(t)$ represents
cardiac mechanical activity, $\mathcal{H}_{p}(\cdot)$ captures the
position-dependent generation and propagation of cardiac motion, and
$\mathbf{n}_{p}(t)$ represents measurement noise and other disturbances.

Since cardiac anatomy affects how mechanical motion is generated and
propagated, inertial measurements at different sensing locations provide
complementary observations of the same underlying anatomy. This motivates
us to infer cardiac structure from multi-position inertial sensing.
Directly recovering 3D cardiac anatomy from sparse body-surface inertial
observations, however, is highly underdetermined. Fortunately, human hearts
share a common anatomical topology and vary within a constrained structural
space. \sys{} therefore first learns a compact cardiac shape space from CT
data and then maps multi-position inertial signals into this space. By
constraining reconstruction with anatomical priors, \sys{} reduces the
solution space of the inverse problem and enables personalized 3D cardiac
reconstruction.

\begin{figure}[!htb]
  \centering
  \includegraphics[width=\linewidth]{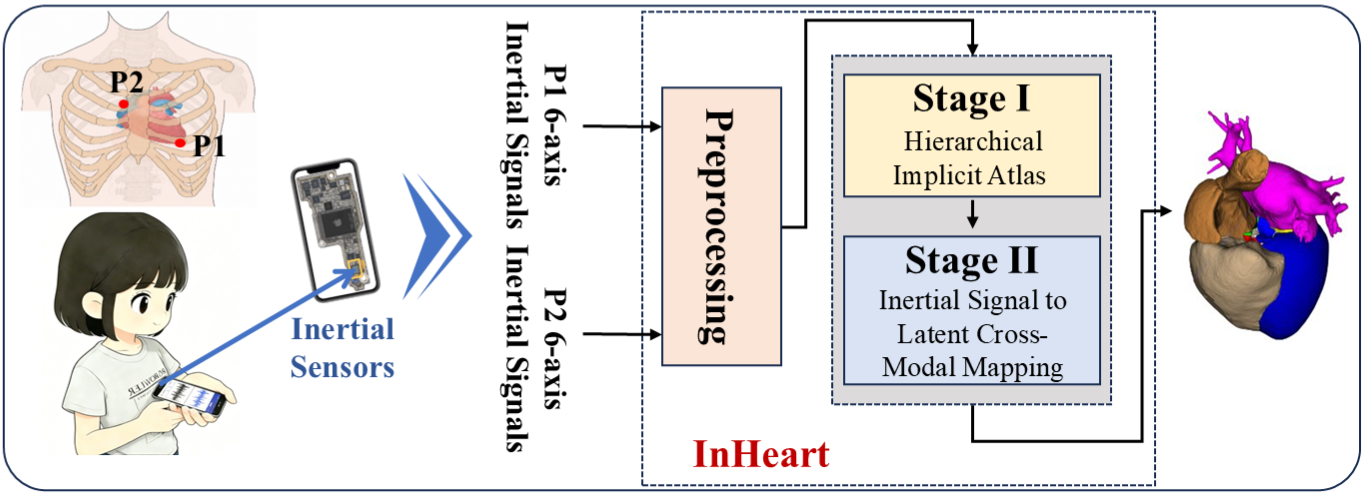}
  \caption{System overview of \sys{}.}
  \label{fig:system_overview}
  \Description{System overview of \sys{}}
  \vspace{-0.2in}
\end{figure}

  \vspace{-0.1in}
\section{SYSTEM OVERVIEW}
As shown in Fig.~\ref{fig:system_overview}, \sys{} reconstructs personalized 3D cardiac structures from one-dimensional mechanical vibrations captured by smartphone inertial sensors. The user places the smartphone at two cardiac sensing positions: the mitral valve region (\textbf{P1}) and aortic valve region (\textbf{P2}). The system acquires accelerometer and gyroscope signals and processes them through three stages: inertial/CT preprocessing, hierarchical implicit atlas construction, and inertial-to-latent cross-modal mapping.
\textbf{Preprocessing.} For inertial signals, we first perform coordinate alignment to transform device-local acceleration into a unified reference frame, reducing variations caused by phone placement and user orientation. We then apply a high-pass filter to suppress low-frequency body-motion disturbances while preserving cardiac vibrations. For CT data, we perform voxel resampling, organ extraction, label fusion, mesh generation, and spatial alignment to obtain standardized multi-organ 3D representations for atlas construction and deformation modeling.
\textbf{Stage I: Hierarchical Implicit Atlas.} We construct a compact hierarchical representation of the 3D cardiac anatomy using global and local latent variables to encode overall morphology and individual organ structures. An implicit template bank further captures representative cardiac shapes, with subject-specific anatomy modeled through template selection and deformation. This design exploits common anatomical structure while accommodating inter-subject variations.
\textbf{Stage II: Inertial-to-Latent Cross-Modal Mapping.} A dual-stream waveform encoder separately extracts features from the two sensing positions, followed by adaptive position-weighted fusion to learn their complementary contributions to different cardiac structures. The fused features are mapped to the global and local latent spaces, yielding the final 3D cardiac representation.

Leveraging commodity smartphone inertial sensors, \sys{} requires no additional hardware. The user only needs to perform short measurements at the two designated positions, after which the system automatically reconstructs a personalized 3D cardiac structure, enabling low-cost and repeatable mobile cardiac monitoring.

\vspace{-0.1in}
\section{SYSTEM DESIGN}
\subsection{Data Preprocessing}

\subsubsection{CT Data Preprocessing}

We first resample all cardiac CT volumes to isotropic 1~mm voxels to standardize spatial resolution across scans. We then extract binary masks for all cardiac structures and reconstruct their triangular meshes using Marching Cubes. The meshes are centroid-normalized and aligned to a unified coordinate system through PCA-based initialization followed by rigid ICP registration~\cite{besl1992method}, removing inter-subject pose variations and providing standardized geometric inputs for subsequent atlas construction and deformation modeling.

\begin{figure}[t]
  \centering
  \includegraphics[width=\linewidth]{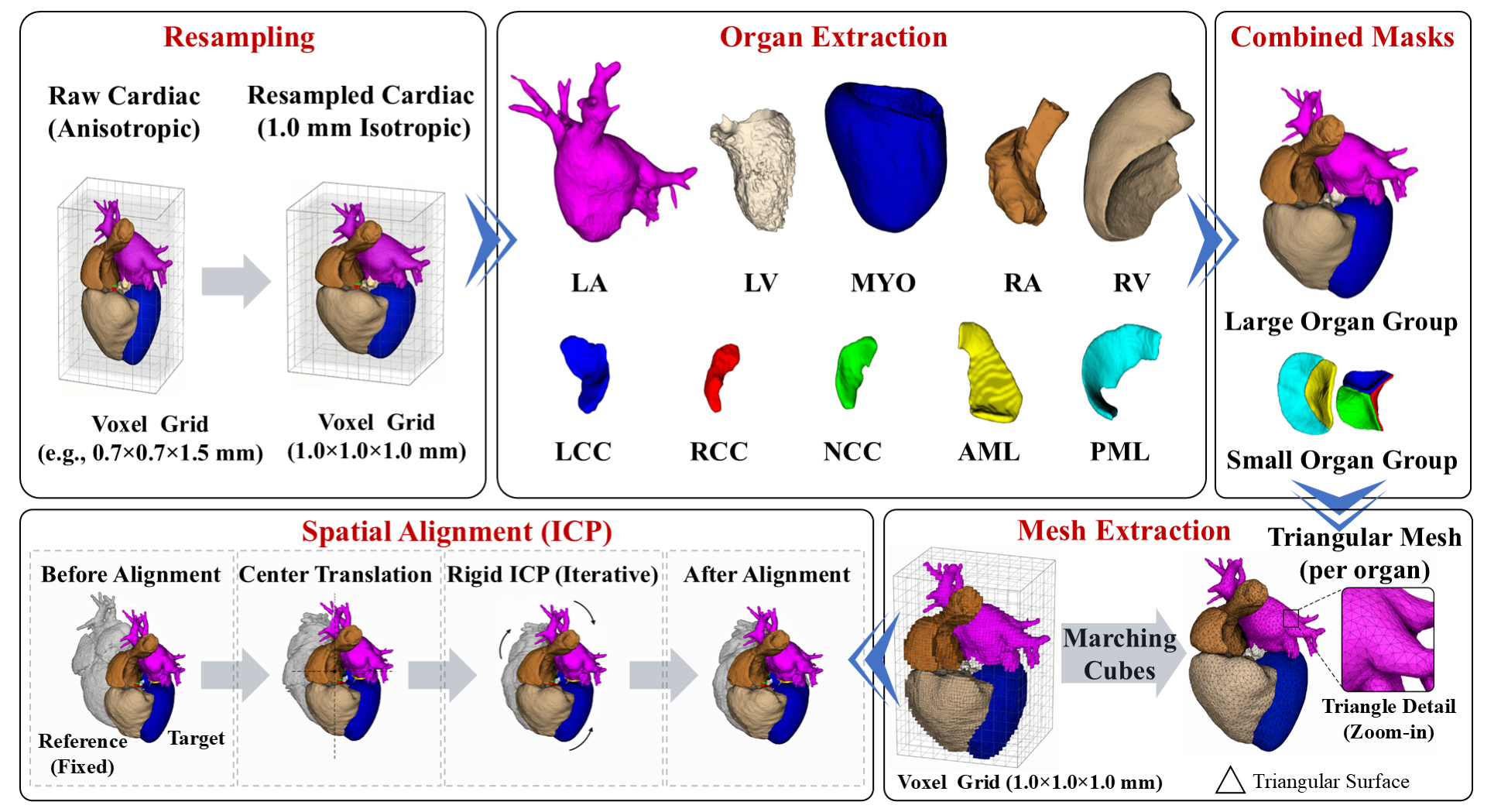}
  \caption{CT data preprocessing flowchart.}
  \label{fig:CT_preprocessing}
  \vspace{-0.2in}
\end{figure}

As shown in Fig.~\ref{fig:CT_preprocessing}, a detailed step-by-step description is provided as follows.
\textbf{(1) Resampling:} Raw CT data are resampled to 1.0 mm isotropic voxels, with cubic spline interpolation for CT images and nearest-neighbor interpolation for label maps. 
\textbf{(2) Organ Extraction:} We classify all organs into two categories, large and small, by clustering the pixel counts of each organ, thereby facilitating subsequent modeling and reconstruction (Section~\ref{sec: stage1}). Ten binary masks are extracted: large organs---left atrium (LA), left ventricle (LV), left ventricular myocardium (MYO), right atrium (RA), right ventricle (RV); small organs---right coronary cusp (RCC), non-coronary cusp (NCC), left coronary cusp (LCC), anterior mitral leaflet (AML), posterior mitral leaflet (PML). Only the largest connected component is retained per organ to remove segmentation noise. 
\textbf{(3) Combined Masks:} Organ masks are merged into two multi-class label volumes: the large organ groups (BG=0, LA=1, LV=2, MYO=3, RA=4, RV=5) and the small organ groups (BG=0, RCC=1, NCC=2, LCC=3, AML=4, PML=5). 
\textbf{(4) Mesh Extraction:} Marching Cubes~\cite{lorensen1987marching} extracts triangular surface meshes (.obj) per organ with vertex-level semantic labels. 
\textbf{(5) Spatial Alignment:} All cardiac meshes are aligned using the ICP algorithm with a two-step procedure (center translation $\rightarrow$ rigid ICP), using a random fixed sample as reference, removing inter-subject global pose differences.

\subsubsection{Inertial Signal Preprocessing}

During smartphone-based sensing, users may remain standing, sitting, or lying down, causing continuous changes in device orientation as the phone moves with the torso. Such motion introduces persistent rotations between the local sensor coordinate system and the global reference frame. To eliminate the resulting coordinate-dependent errors, we employ the Madgwick attitude estimation algorithm~\cite{madgwick2010efficient} to fuse inertial measurements and estimate the sensor orientation in real time. The resulting quaternion is used to transform inertial measurements from the device-local frame into a unified global frame (i.e., the Earth frame). This transformation removes systematic variations caused by device tilting, rotation, and placement angle, making subsequent feature extraction less sensitive to device placement and improving robustness across users and sensing conditions.
We further extract cardiac-induced inertial vibrations from the raw measurements. These signals mainly occupy frequencies above 0.8 Hz \cite{wang2018unlock}, while respiration, postural changes, and slow body motion introduce stronger low-frequency interference. We therefore apply a second-order Butterworth high-pass filter with a cutoff frequency of 0.8 Hz to both accelerometer and gyroscope signals, suppressing baseline drift and slow-motion artifacts while preserving cardiac-related components.

\vspace{-0.1in}
\subsection{Stage I: Hierarchical Implicit Atlas}\label{sec: stage1}

\subsubsection{Problem Formulation and Motivation for Group-wise Modeling}

The ten cardiac structures we reconstruct exhibit extreme voxel count imbalance. The five large organs---LA, LV, MYO, RA, RV---constitute over 95\% of total cardiac volume. The LV cavity alone typically contains approximately 80,000 voxels (at 1 mm isotropic sampling). In contrast, the five small organs---three aortic valve cusps and two mitral valve leaflets---collectively occupy less than 5\% of total volume, with a single leaflet typically comprising only 200--500 voxels, differing from the LV by more than two orders of magnitude.
This extreme imbalance means that joint training of all ten organs in a single model would cause the cross-entropy loss to be dominated by background and large-organ voxels, completely submerging the gradient signal for small organs. Within the HIA model, mean pooling in the anatomical attention module already dilutes part-code gradients, compounding this with class imbalance would inevitably collapse small-organ latent codes to zero.
We therefore adopt a divide-and-conquer strategy: given $N$ cardiac CT volumes, a large-organ HIA and a small-organ HIA are trained independently. Each model learns $f_\theta: (\mathbf{z}, \mathbf{x}) \mapsto \mathbf{p}$, where $\mathbf{z}$ is the subject-specific latent code, $\mathbf{x} \in \mathbb{R}^3$ is a spatial coordinate, and $\mathbf{p} \in \Delta^5$ is a probability vector over six classes (background + five organs).
As shown in Fig.~\ref{fig: stage1}, the HIA model mainly consists of four tightly coupled components: 
(1) hierarchical latent representation, 
(2) learnable template bank with straight-through hard selection, 
(3) anatomical attention module with direct part pathway, and 
(4) deformation network and occupancy decoder. 
The large-organ and small-organ HIA models share the identical architecture but use independently trained parameters and implicit template libraries.
For brevity, unless otherwise specified for particular processing steps, all subsequent demonstrations and analyses are conducted using large organ groups as examples, with analogous results applicable to the small organ groups.

\subsubsection{Hierarchical Latent Representation}

Each subject is represented by two types of latent vectors stored in differentiable embedding libraries.
\textbf{Global latent code} $\mathbf{z}_g \in \mathbb{R}^{64}$ captures coarse shape features including overall heart size, orientation, and inter-chamber proportions. It is initialized from a zero-mean Gaussian $\mathcal{N}(0, 0.05^2)$.
\textbf{Part-level latent codes} $\mathbf{z}_p^{(k)} \in \mathbb{R}^{16}$, where $k \in \{\text{LA}, \text{LV}, \text{RA}, \text{RV}\}$, encode organ-specific geometric variations such as local chamber dilation or focal wall thickening. 
Part codes are initialized from $\mathcal{N}(0, 0.10^2)$---twice the standard deviation of the global code. This is a deliberate design choice: part codes must pass through mean pooling in the anatomical attention module to reach the deformation network, making their gradient path inherently weaker than that of the global code (Section \ref{sec:attention}). The larger initialization scale helps maintain non-zero activation during early training.
It is worth noting that the MYO is not assigned an independent part latent code. This design is anatomically motivated: the myocardium forms the muscular walls surrounding the ventricles, and its geometry is strongly constrained by the spatial configuration of the adjacent cardiac chambers. Therefore, introducing an independent latent code for the MYO would provide limited additional morphological information while introducing degrees of freedom that are highly correlated with those of the chamber-specific latents. This redundancy would unnecessarily increase the dimensionality of the latent space and make the local latent variables less disentangled, thereby reducing their controllability and interpretability.
Instead, we represent the MYO implicitly through an attention-based weighted fusion of the global latent variable and the chamber-specific local latent variables. In this way, the MYO representation remains conditioned on the anatomical configuration of the cardiac chambers, promoting geometric consistency between the myocardium and surrounding structures while preserving a compact and interpretable latent space.

\subsubsection{Template-Based Shape Prior with Hard Selection}

\begin{figure}[t]
  \centering
  \includegraphics[width=\linewidth]{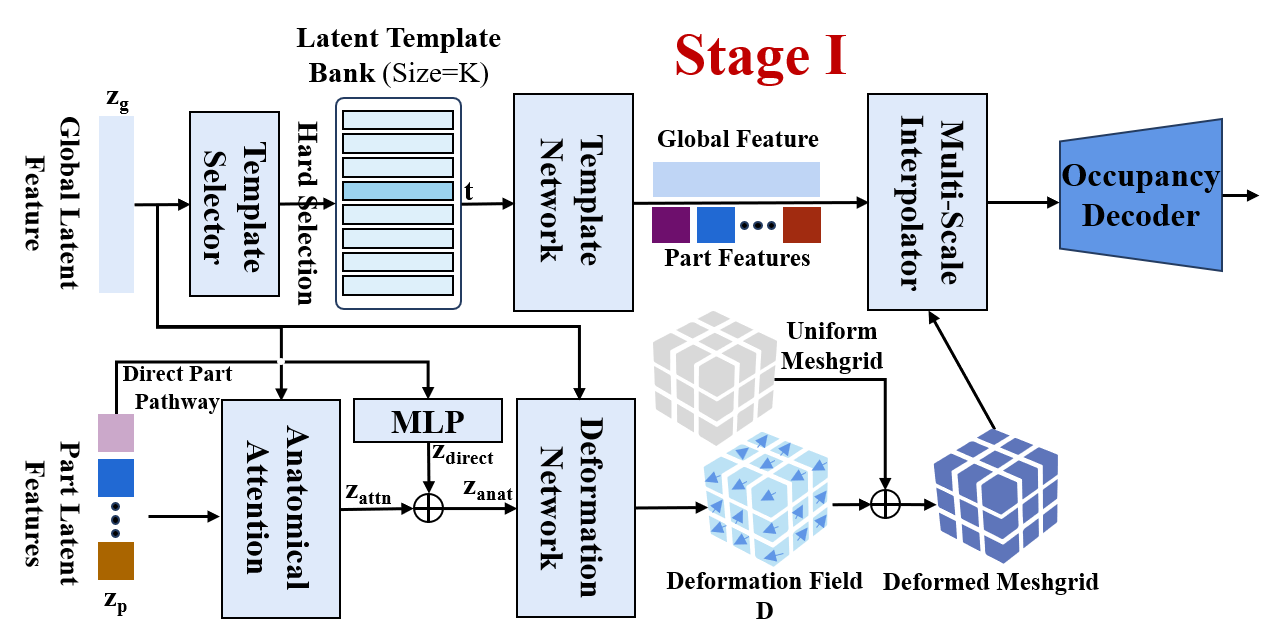}
  \caption{The model structure of Stage I.}
  \label{fig: stage1}
  \Description{The model structure of Stage I}
  \vspace{-0.2in}
\end{figure}

Implicit atlas models face a core tension: balancing population-level shape sharing (ensuring representation generalizability) with subject-level expressiveness (ensuring unique anatomical features are not averaged away). Pure autoencoder architectures tend to memorize training samples without generalization, while pure generative models (e.g., standard VAEs) tend to produce overly smooth ``average hearts.''
We resolve this tension by introducing a learnable template bank $\mathcal{T} = \{\mathbf{t}_j \in \mathbb{R}^{96}\}_{j=1}^K$ with $K=8$ templates. Each template encodes a typical ``heart type'' defined by a shape prototype---e.g., certain templates may represent ``blunt-apex'' hearts while others encode ``elongated-apex'' morphologies.
For model training, the template bank serves as an implicit regularization constraint, enabling the model to learn shared anatomical priors.
\begin{sloppypar} As shown in Fig.~\ref{fig: stage1}, a lightweight selection network $s_\phi: \mathbb{R}^{64} \to \Delta^{K-1}$ maps $\mathbf{z}_g$ through a three-layer MLP (64$\rightarrow$128$\rightarrow$64$\rightarrow$$K$) followed by softmax to a categorical distribution over templates. \end{sloppypar}
The forward pass employs the \textbf{straight-through Gumbel-hard estimator}~\cite{jang2017categorical}: soft assignment weights $\mathbf{w}^{\text{soft}}$ are discretized via argmax into one-hot vectors $\mathbf{w}^{\text{hard}}$, with gradients propagated through $\mathbf{w}^{\text{ste}} = \mathbf{w}^{\text{hard}} - \mathbf{w}^{\text{soft}}.\text{detach}() + \mathbf{w}^{\text{soft}}$.
Hard selection rather than soft weighting is a critical design decision. In early training (when latent code values are small and poorly differentiated), all subjects' $\mathbf{z}_g$ values cluster near zero, and soft convex combinations would produce nearly identical template representations regardless of input---causing $\mathbf{z}_g$ to contribute vanishing marginal impact to the loss, gradient signals to vanish, and latent codes to collapse to zero. Hard selection forces each subject to choose exactly one template from the very first training step, establishing a one-to-one subject-template correspondence that provides sustained, strong gradient signals for both $\mathbf{z}_g$ (via the selection network) and template codes (via the deformation loss).
The selected template code $\mathbf{t}$ is decoded by a convolutional template network: a fully-connected layer followed by three transposed convolution blocks ($4^3 \rightarrow 8^3 \rightarrow 16^3 \rightarrow 32^3$), generating multi-scale feature maps at four resolutions with two groups of 32 channels each: \textbf{global features} capturing the template's overall structural layout (chamber contours, relative positions) and \textbf{local features} encoding fine-grained boundary details (e.g., valve attachment points).

\subsubsection{Anatomical Attention and Direct Part Pathway}
\label{sec:attention}

The template network provides an ``anatomically neutral'' representation, it encodes the population-shared template of cardiac shape but contains no subject-specific organ-level deformation information. We introduce an anatomical attention module to inject organ-specific variation into the deformation process.
First, $\mathbf{z}_g$ is projected to 16 dimensions and concatenated with the four part codes $\mathbf{z}_p$. A four-head multi-head self-attention mechanism \cite{vaswani2017attention} operates on this sequence, enabling each token to attend to contextual information from other organ codes (e.g., the LA code can leverage LV code information, since left atrial size is physiologically coupled to left ventricular volume). The five attention outputs are mean-pooled and passed through an MLP (16$\rightarrow$64$\rightarrow$96) to produce the attention-aggregated feature $\mathbf{z}_{\text{attn}} \in \mathbb{R}^{96}$.
Pure attention design suffers from a known failure mode: mean pooling dilutes the gradient signal to each part code by approximately 5$\times$ (denominator of 5 tokens), causing $\mathbf{z}_p$ to gradually decay to zero during training. 
To overcome this, we add a \textbf{direct part pathway}: the four flattened part codes are concatenated as $\mathbf{z}_p^{\text{flat}} \in \mathbb{R}^{64}$ and passed through an independent two-layer MLP (64$\rightarrow$64$\rightarrow$96) that completely bypasses the attention mechanism. The final anatomical feature is the sum:
$\mathbf{z}_{\text{anat}} = \mathbf{z}_{\text{attn}} + \mathbf{z}_{\text{direct}}$.
This design provides each part code with an unobstructed gradient channel: even when mean pooling in the attention module attenuates gradients, the direct pathway backpropagates the loss gradient with respect to $\mathbf{z}_p$ losslessly. Experiments confirm this simple addition as the most effective countermeasure against part-code collapse.

\subsubsection{Deformation and Occupancy Decoding}

Deformation Network: To model subject-specific anatomy beyond the shared template, a deformation network maps the concatenation of the global latent $\mathbf{z}_{\text{global}}\in\mathbb{R}^{64}$ and the anatomy-aware latent $\mathbf{z}_{\text{anatomy}}\in\mathbb{R}^{96}$ to a dense displacement field $\mathbf{D}\in\mathbb{R}^{3\times 32^3}$. It comprises an MLP ($160\to256\to128\to64$) followed by a transposed-convolution decoder that upsamples a $4^3$ feature volume to the full $32^3$ grid (channels $256\to128\to64\to32$), with a final convolutional layer producing three displacement channels. A $\tanh$ activation scaled by a bound of $0.5$ constrains the displacement magnitude, and the canonical grid is warped as $\mathbf{x}'=\mathbf{x}+\mathbf{D}(\mathbf{x})$. This yields subject-specific geometry while the shared template remains a stable anatomical prior.
Furthermore, the deformed meshgrid is trilinearly interpolated from features \cite{yang2024generating} from the template network's multi-scale feature volumes (Multi-Scale Interpolator). The occupancy decoder is a five-layer MLP (259$\rightarrow$512$\rightarrow$512$\rightarrow$256$\rightarrow$128$\rightarrow$6) that processes each deformed coordinate and its interpolated global and local features, outputting per-voxel organ classification logits. The input dimension of 259 comprises 3 spatial coordinates plus 256 feature channels (128 per channel group) from the two finest resolutions.

\subsubsection{Training Objectives and Anti-Collapse Design}

\textbf{Large Organ HIA} is trained end-to-end with a composite loss:
\begin{equation}
    \mathcal{L}_{\text{large}} = \mathcal{L}_{\text{CE}} + \lambda_d \mathcal{L}_{\text{deform}} + \lambda_t \mathcal{L}_{\text{template}}
\end{equation}
$\mathcal{L}_{\text{CE}}$ is class-weighted cross-entropy with weights 1.5 for LA and RA (smaller, irregularly-shaped atria), 1.0 for LV, MYO, and RV, and 0.1 for background. $\mathcal{L}_{\text{deform}} = 0.01 \|\mathbf{D}\|_2^2$ penalizes spatial discontinuities in the deformation field, encouraging smooth, physically plausible displacements. $\mathcal{L}_{\text{template}} = 0.01 \sum_{i \neq j} (\tilde{\mathbf{t}}_i^\top \tilde{\mathbf{t}}_j)^2$, where $\tilde{\mathbf{t}}_i$ are L2-normalized template codes, penalizes inter-template cosine similarity to promote diversity in the template bank.

\textbf{Small Organ HIA training differences:} Small organs (RCC/NCC/LCC/AML/PML) contain 1/100 to 1/500 the voxels of large organs, facing extreme class imbalance. The small-organ HIA employs four differentiated strategies:
(1) Class weights elevated to 15$\times$ (vs.\ background): Each valve leaflet's class weight is increased to 15$\times$, so misclassifying one leaflet voxel is penalized equivalently to 15 background voxels.
(2) Focused sampling: Instead of uniform sampling across the entire cardiac volume ($\sim$150$\times$150$\times$150 mm$^3$), sampling is concentrated within $\pm$10 mm of each small organ's bounding box, ensuring $>$90\% of training points fall on or near the leaflet regions.
(3) Focal Loss~\cite{lin2017focal} replacing cross-entropy: With $\gamma=2.0$, well-classified background points are down-weighted, automatically focusing the model on difficult boundary regions without manual hard-negative mining.
(4) Resolution elevated to $64^3$: At $32^3$, each grid cell corresponds to $\sim$4.7 mm in physical space, insufficient to capture leaflet curvature (3--5 mm typical diameter). At $64^3$ ($\sim$2.3 mm resolution), each leaflet spans 2--4 voxels per dimension, substantially improving surface reconstruction fidelity.

\begin{figure}[t]
  \centering
  \includegraphics[width=\linewidth]{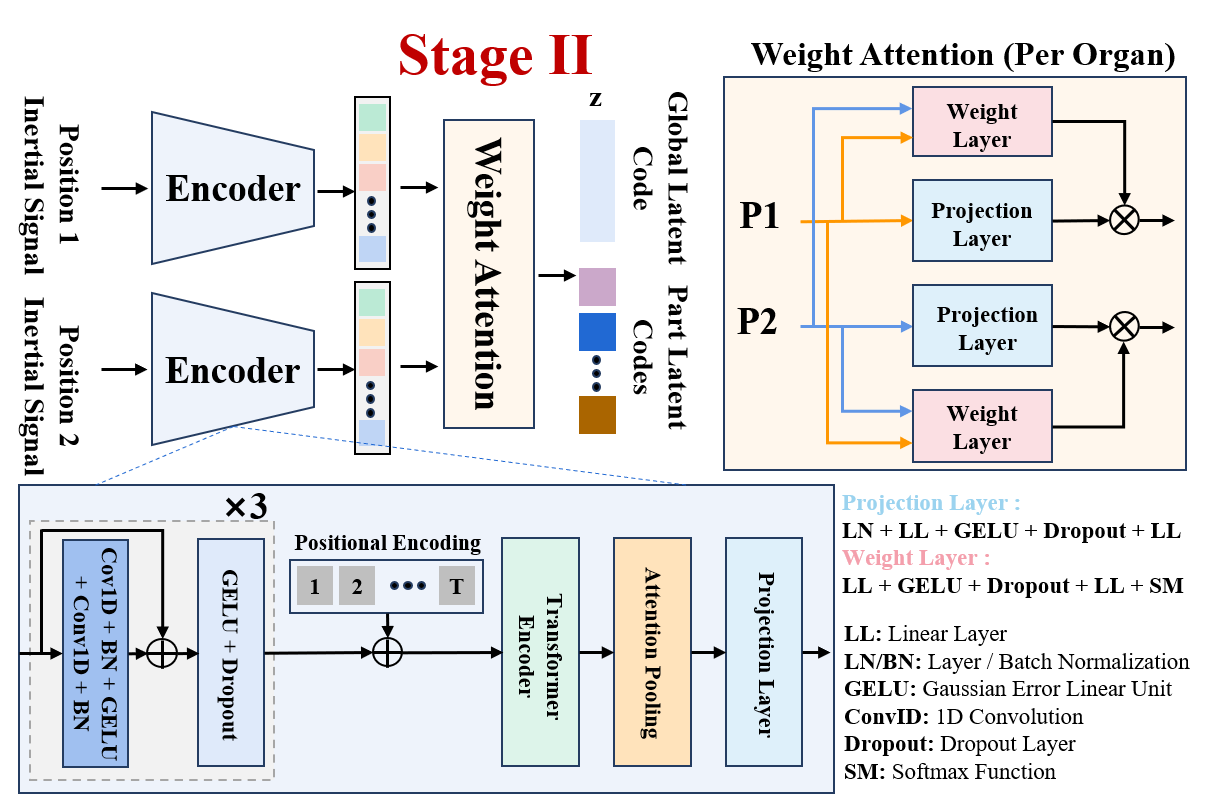}
  \caption{The model structure of Stage II.}
  \label{fig: stage2}
  \Description{The model structure of Stage II}
  \vspace{-0.2in}
\end{figure}

\subsection{Stage II: Inertial Signal to Latent Cross-Modal Mapping}

\subsubsection{Problem Definition and Core Challenges}

Stage II aims to learn two encoder groups, a large organ encoder $g_\psi^{\text{large}}$ and a small organ encoder $g_\psi^{\text{small}}$, that map dual-position inertial signal waveforms to the respective 128-dimensional latent spaces, enabling reconstruction of all ten organs without CT.
Some core challenges confront this cross-modal mapping. 
First, extreme information compression: raw input (2 positions $\times$ 6 channels $\times$ 400 samples = 4,800 dimensions) must predict 128-dim $\times$ 2 latent vectors. 
Second, low-norm targets: Minimum latent codes trained in HIA exist $\|\mathbf{z}\|_{min} \approx 0.08$, making the trivial zero-vector prediction an attractive solution with low-error. 
Third, differential spatial sensitivity: P1 is more sensitive to the mitral valve (AML/PML) and LV apex, while P2 is more sensitive to aortic valve structures (RCC/NCC/LCC). 

\subsubsection{Dual-Stream Waveform Encoder Architecture}

As shown in the left of Fig.~\ref{fig: stage2}, the encoder employs a dual-stream independent architecture with Siamese parameter sharing, fused at the output through learnable adaptive weighting.
The \textbf{Encoder} consists of three sequential steps. \textbf{Residual Convolution Backbone:} Three ResidualConvBlocks, each containing two 1D convolutions (kernel sizes 7/3/3, strides 1/2/2), BatchNorm, GELU activation, and a residual skip connection. Input channels=6, channel expansion 64$\rightarrow$128$\rightarrow$256, sequence length 400$\rightarrow$200$\rightarrow$100. GELU is chosen over ReLU to preserve negative-value information (backward chest motion), which ReLU would entirely truncate. 
\textbf{Transformer Temporal Modeling~\cite{vaswani2017attention}:} The convolutional output is reshaped from $(256, 100)$ to $(100, 256)$ and processed by two standard Transformer encoder layers ($d_{\text{model}}=256$, 4 heads, FFN dimension 1,024, GELU). Self-attention directly models long-range dependencies between any two time steps, preserving fine-grained temporal information about S1/S2 events that global pooling would obliterate. 
\textbf{Attention Pooling:} A learnable query vector $\mathbf{q} \in \mathbb{R}^{256}$ applies multi-head attention pooling over the 100 time steps, compressing the sequence to a fixed-length vector $\mathbf{h}_i \in \mathbb{R}^{128}$.

\subsubsection{Adaptive Weighted Fusion}

As shown in the right of Fig.~\ref{fig: stage2}, After producing $\mathbf{h}_1$ and $\mathbf{h}_2$, fusion allocates independent, learnable position weights for each output dimension group.
For \textbf{global latent code} prediction:
$$\hat{\mathbf{z}}_g = w_g^{(1)} \cdot \phi_g^{(1)}(\mathbf{h}_1) + w_g^{(2)} \cdot \phi_g^{(2)}(\mathbf{h}_2)$$
$$[w_g^{(1)}, w_g^{(2)}] = \text{softmax}(\text{MLP}_g([\mathbf{h}_1; \mathbf{h}_2]))$$
For \textbf{part latent codes} ($k \in \{\text{LA}, \text{LV}, \text{RA}, \text{RV}\}$):
$$\hat{\mathbf{z}}_p^{(k)} = w_p^{k,(1)} \cdot \phi_p^{k,(1)}(\mathbf{h}_1) + w_p^{k,(2)} \cdot \phi_p^{k,(2)}(\mathbf{h}_2)$$
\begin{sloppypar}Each organ $k$ has independent projection heads $\phi_p^{k,(1)}, \phi_p^{k,(2)}$ (128$\rightarrow$16) and independent weight MLPs (256$\rightarrow$128$\rightarrow$2$\rightarrow$softmax). \end{sloppypar}
This allows five different position-weight combinations for the five organ-specific codes. Experiments confirm that P2 fusion weights consistently exceed P1 weights, particularly for left-heart system codes (LA, LV), consistent with the hypothesis that apical signals carry richer chamber vibration information.

\subsubsection{Training Strategy}

The encoder is trained to minimize the Huber loss between predicted and CT-derived latent codes. 
To prevent overfitting, data augmentations are applied: amplitude scaling (0.9--1.1) and additive Gaussian noise ($\sigma = 0.001$). All Stage I parameters (HIA encoder + decoder) are strictly frozen during Stage II training, ensuring that CT-derived structural quality is never degraded by sensor signal noise. Detailed training hyperparameters are provided in Section \ref{sec:training_setup}.

\section{EXPERIMENTAL SETUP}
\subsection{Dataset Setup}\label{sec: dataset setup}

\begin{figure}[t]
\begin{minipage}[t]{0.47\linewidth}
    \centering
  \includegraphics[width=\linewidth]{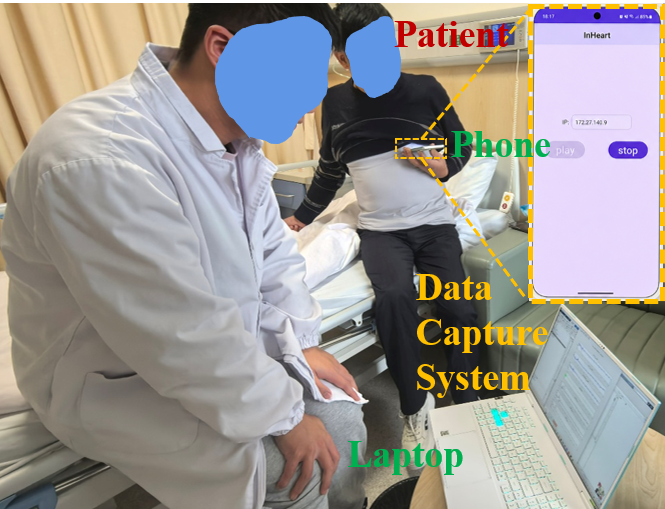}
  \caption{The data capture system and collection scenario.}
  \label{fig:capture_scene}
  \Description{capture scene}
\end{minipage}
\hfill
\begin{minipage}[t]{0.51\linewidth}
  \centering
  \includegraphics[width=\linewidth]{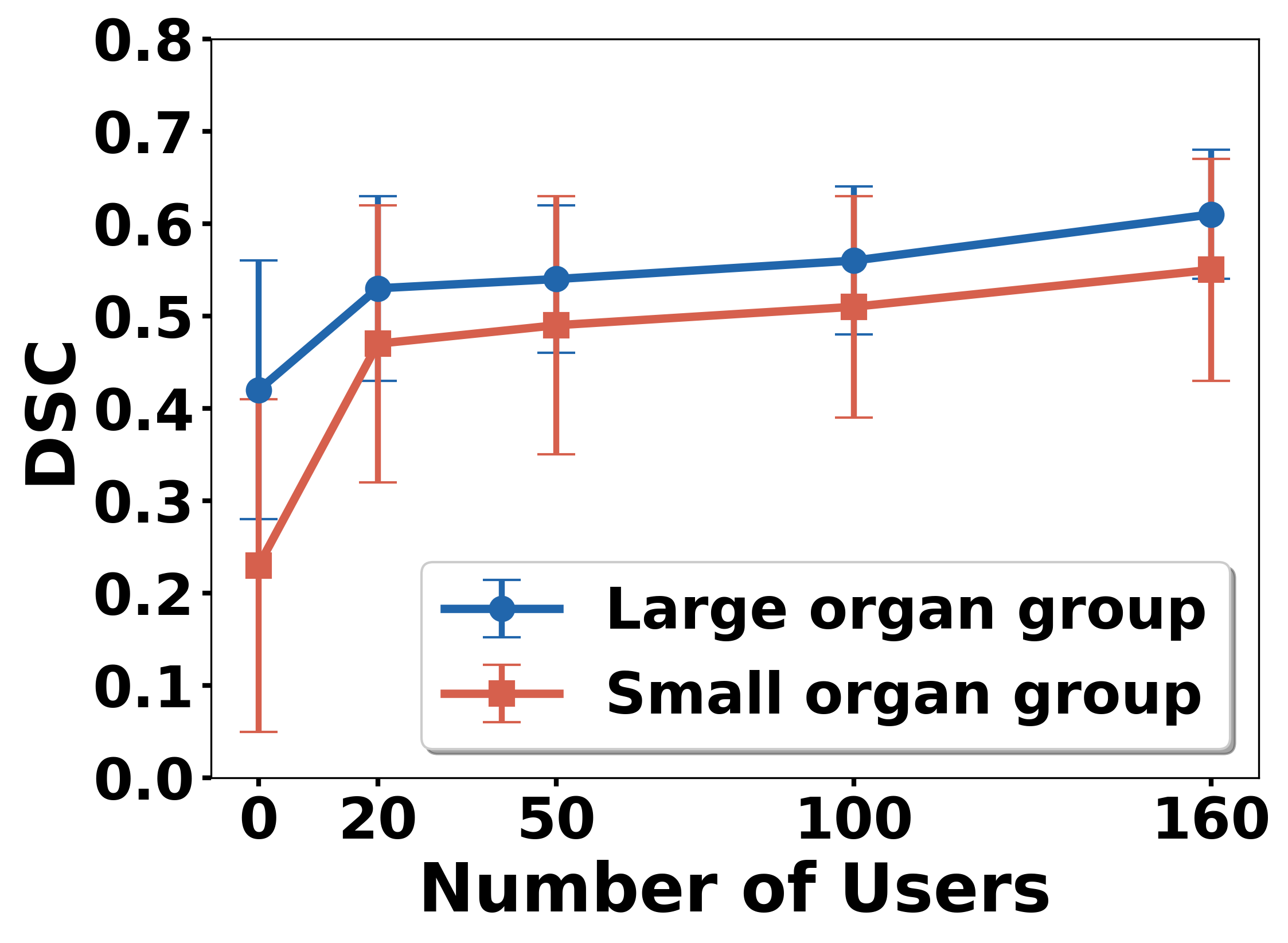}
  \caption{Cross-subject performance with different numbers of users.}
  \label{fig: Cross-subject performance}
  \Description{Cross-subject performance}
\end{minipage}
\vspace{-0.2in}
\end{figure}

We constructed the largest known paired CT-inertial dataset with a tertiary hospital, comprising 160 subjects (70 females, 90 males) with contrast-enhanced cardiac CT and synchronized inertial signals.
Among them, 20 are healthy participants and 140 have cardiac diseases, including atrial fibrillation, aortic regurgitation, atrial flutter, premature ventricular contractions, coronary artery disease, and myocardial infarction. CT scans are gated at end-diastole, when cardiac motion is relatively limited and chamber volumes are maximal. Inertial signals are collected at two standard sensing positions (P1 and P2) using OnePlus Ace3 Pro (Ace3 Pro), Samsung S10 (S10), and OnePlus 15T (15T) at about 400~Hz. The phone-to-chest contact angle is unconstrained to allow natural holding orientations, as shown in Fig.~\ref{fig:capture_scene}.
For each subject and position, we collect 12 recordings of 10~s. Two recordings are randomly held out for testing and the remaining ten for training. The split is performed at the recording level before signal segmentation to prevent temporal overlap. 
Each recording is segmented with a 1.5-s sliding window and 0.5-s stride, yielding segments covering approximately 1.5 cardiac cycles at a heart rate of $\sim$60~bpm. Each segment is paired with the subject's CT volume, resulting in over 38,000 segments in total.
For cross-subject evaluation, we perform a 10-round repeated hold-out (RHO) evaluation, where we hold out one distinct subject for testing in each round and use the remaining subjects for training.
For non-cross-subject evaluation, the ten training recordings are used for subject-specific training and the two held-out recordings for testing, simulating longitudinal monitoring. Since splitting precedes segmentation, no overlapping segments are shared across training and test datasets.
All experimental procedures were approved by our institutional review board (IRB).

\subsection{Training Setup}
\label{sec:training_setup}

All experiments run on two NVIDIA RTX 4070 Ti Super GPUs.
\noindent\textbf{Stage I:} Due to the memory constraints of each cardiac CT volume, training proceeds with a batch size of 2 subjects. Models are trained for 2,000 epochs using the AdamW optimizer~\cite{loshchilov2019decoupled} with $\beta_1=0.9$, $\beta_2=0.999$, and an initial learning rate of $3 \times 10^{-4}$, reduced by a factor of 0.1 at epochs 800 and 1,200 via a multi-step scheduler. 
\noindent\textbf{Stage II:} The Huber loss function ($\delta = 0.01$) is used, which switches to L2 loss near zero for smooth gradient behavior. Training uses the AdamW optimizer with a learning rate of $1 \times 10^{-4}$ and cosine annealing to $1 \times 10^{-6}$, a batch size of 128 inertial signal segments, and a total of 2,000 epochs. The large-organ and small-organ encoders are trained independently.

\subsection{Evaluation Metrics}

We evaluate reconstruction quality from both volumetric and surface perspectives using four complementary metrics. 
\textbf{Dice Similarity Coefficient (DSC):}
$\text{DSC} = 2|P \cap G| / (|P| + |G|)$,
where $P$ and $G$ denote the predicted and ground-truth voxel sets, respectively. 
DSC measures the degree of volumetric overlap between the reconstructed and reference structures, with values ranging from 0 to 1, where 1 indicates perfect agreement. 
\textbf{Average Surface Distance (ASD, mm):}
ASD measures the mean bidirectional Euclidean distance between the predicted and ground-truth surfaces, providing a direct measure of geometric deviation. Lower ASD indicates closer surface alignment and therefore more accurate shape reconstruction. 
\textbf{95\% Hausdorff Distance (HD95, mm):}
HD95 is defined as the 95th percentile of the bidirectional surface-distance distribution. Unlike the maximum Hausdorff distance, HD95 is less sensitive to isolated outliers while still capturing substantial local reconstruction errors, lower values indicate better geometric consistency.
\textbf{Latent Reconstruction Similarity:}
$\mathrm{CosSim}(\hat{\mathbf{z}},\mathbf{z}^{\mathrm{CT}}) = \frac{\hat{\mathbf{z}}^{\top}\mathbf{z}^{\mathrm{CT}}}
{\|\hat{\mathbf{z}}\|_2\|\mathbf{z}^{\mathrm{CT}}\|_2}$ measures the cosine similarity between the latent representation predicted from inertial signals, $\hat{\mathbf{z}}$, and the corresponding latent representation encoded from CT, $\mathbf{z}^{\mathrm{CT}}$. It evaluates the alignment between the two representations in the latent space while being invariant to their magnitudes, with higher values indicating better cross-modal latent-space alignment.

We report the DSC as the primary metric, as it most explicitly reflects the discrepancy between the reconstructed 3D structure and the original 3D labels.

\section{RESULTS AND EVALUATION}

\begin{table}[h]
  \centering
  \caption{The results of 3D reconstruction.}
  \label{tab:noncross}
  \begin{tabular}{lccc}
    \toprule
    \textbf{Organ} & \textbf{DSC $\uparrow$} & \textbf{ASD (mm) $\downarrow$} & \textbf{HD95 (mm) $\downarrow$}\\
    \midrule
    \multicolumn{4}{c}{\textit{Large Organ Group}} \\
    LA   & 0.89 $\pm$ 0.12 & 0.36 $\pm$ 0.38 & 1.31 $\pm$ 0.88 \\
    LV   & 0.92 $\pm$ 0.13 & 0.19 $\pm$ 0.32 & 0.80 $\pm$ 0.81 \\
    MYO  & 0.92 $\pm$ 0.13 & 0.18 $\pm$ 0.25 & 0.80 $\pm$ 0.67 \\
    RA   & 0.91 $\pm$ 0.13 & 0.28 $\pm$ 0.39 & 1.02 $\pm$ 0.92 \\
    RV   & 0.93 $\pm$ 0.10 & 0.21 $\pm$ 0.28 & 0.90 $\pm$ 0.74 \\
    \textbf{Similarity} & \multicolumn{3}{c}{0.93 $\pm$ 0.01} \\
    \midrule
    \multicolumn{4}{c}{\textit{Small Organ Group}} \\
    RCC  & 0.82 $\pm$ 0.15 & 0.62 $\pm$ 0.21  & 2.45 $\pm$ 0.85\\
    NCC  & 0.81 $\pm$ 0.15 & 0.68 $\pm$ 0.24  & 2.61 $\pm$ 0.91\\
    LCC  & 0.80 $\pm$ 0.16 & 0.72 $\pm$ 0.26  & 2.72 $\pm$ 0.94\\
    AML  & 0.84 $\pm$ 0.14 & 0.55 $\pm$ 0.19  & 2.28 $\pm$ 0.78\\
    PML  & 0.83 $\pm$ 0.14 & 0.58 $\pm$ 0.21  & 2.38 $\pm$ 0.82\\
    \textbf{Similarity} & \multicolumn{3}{c}{0.87 $\pm$ 0.13} \\
    \bottomrule
  \end{tabular}
\end{table}

\vspace{-0.1in}
\subsection{Overall Performance}
Table~\ref{tab:noncross} presents results in the overall pipeline. Both the training dataset and the test dataset are derived from different time points of the same user.
Large-organ DSC universally exceeds 0.92, mean DSC reaches 0.92 $\pm$ 0.12---nearly saturating the HIA model's upper bound (Section~\ref{effective_HIA}). This ``ceiling effect'' is strong experimental evidence that inertial signals carry near-complete cardiac structural information within a single subject. 
The similarity between the latent variable reconstructions of both the global and all local organs reaches 0.93 $\pm$ 0.01, indicating that the model can effectively map inertial signals to the latent variable distribution, and that there exists consistency among inertial signals from the same user.
Furthermore, the ASD and HD95 metrics are maintained at satisfactory levels, keeping the physical errors within a reasonable range relative to the ground-truth CT, thus ensuring that they do not affect the assessment of different cardiac structures and diseases.
The performance of the small organ group is also expected to be lower than that of the large organ group, primarily due to the number of pixels involved. With fewer pixels, prediction errors lead to proportionally larger discrepancies. Furthermore, the information content of valve vibrations in inertial signals, while present, is hard for high-fidelity cross-subject morphological prediction at current training scales.

\subsubsection{Comparison with Baselines}

\begin{table}[t]
  \centering
  \caption{Comparison with baseline methods.}
  \label{tab:baselines}
  \begin{tabular}{lcc}
    \toprule
    \textbf{Method} & \textbf{DSC $\uparrow$} \\
    \midrule
    Random initialization (0-case baseline) & 0.02 $\pm$ 0.00  \\
    Constant prediction (mean template) & 0.42 $\pm$ 0.14  \\
    \textbf{\sys{} (ours)} & \textbf{0.92 $\pm$ 0.12}\\
    \bottomrule
  \end{tabular}
  \vspace{-0.2in}
\end{table}

As the first study to investigate 1D cardiac inertial signals for 3D cardiac structure reconstruction, there are no directly comparable prior methods. 
We therefore establish two  baselines: (1) a randomly initialized model without any training, and (2) a mean cardiac template constructed from the training dataset. We use the DSC of the large-organ group for comparison. As expected, the randomly initialized model shows negligible overlap with the ground-truth CT structures, while the mean template achieves only a DSC of 0.42. 
In contrast, our model substantially outperforms both baselines (0.92), demonstrating that it learns subject-specific structural information from inertial signals rather than merely memorizing the training dataset or reproducing the average cardiac shape.
\sys{}'s additional gains arise entirely from neural encoding of subject-specific structural information in inertial signals.

\subsubsection{The Effectiveness of HIA}\label{effective_HIA}
To evaluate the effectiveness of the template bank and latent variables in our constructed HIA model, we use reconstruction metrics for quality assessment in the large organ group. 
To align with the cross-subject evaluation of overall performance, we only use CT samples from users corresponding to the training dataset of Stage II for modeling, showing the accuracy of latent z in reconstructing 3D cardiac structure in HIA.
It reflects the mapping capability of our model from the input latent variable distribution to the 3D structural distribution of CT, i.e., the effectiveness of compressing the 3D structure of the cardiac into one-dimensional latent variables.
The evaluation results are presented in Table~\ref{tab:hia_results}.
The large-organ group achieves a mean DSC of 0.93 with remarkably consistent performance across organs (standard deviation 0.05). LV performs best (DSC=0.96), benefiting from its regular, near-ellipsoidal geometry and thick myocardial wall, which yields a sharp, well-defined endocardial boundary. 
LA is the most challenging organ (DSC=0.89), as shown in Fig~\ref{fig:CT_preprocessing}, as its complex morphology, the highly variable left atrial appendage and multiple pulmonary-vein ostia, induces pronounced inter-subject shape variation together with a thin, blurred wall, so that small surface offsets translate into disproportionately large DSC penalties.

\begin{table}[t]
  \centering
  \caption{HIA model reconstruction performance.}
  \label{tab:hia_results}
  \begin{tabular}{lccc}
    \toprule
    \textbf{Organ} & \textbf{DSC $\uparrow$} & \textbf{ASD (mm) $\downarrow$} & \textbf{HD95 (mm) $\downarrow$} \\
    \midrule
    LA   & 0.89 $\pm$ 0.09 & 0.43 $\pm$ 0.36 & 1.84 $\pm$ 1.25  \\
    LV   & 0.96 $\pm$ 0.05 & 0.12 $\pm$ 0.13 & 0.72 $\pm$ 0.61  \\
    MYO  & 0.95 $\pm$ 0.05 & 0.13 $\pm$ 0.15 & 0.73 $\pm$ 0.66  \\
    RA   & 0.92 $\pm$ 0.06 & 0.27 $\pm$ 0.19 & 1.14 $\pm$ 0.49  \\
    RV   & 0.95 $\pm$ 0.03 & 0.16 $\pm$ 0.11 & 0.92 $\pm$ 0.38  \\
    \textbf{Mean} & \textbf{0.93 $\pm$ 0.05} & \textbf{0.22 $\pm$ 0.17} & \textbf{1.07 $\pm$ 0.55} \\
    \bottomrule
  \end{tabular}
\end{table}

\begin{table}[h]
  \centering
  \caption{Ablation study of HIA model components.}
  \label{tab:hia_ablation}
  \begin{tabular}{lcc}
    \toprule
    \textbf{Model Variant} & \textbf{DSC  $\uparrow$} \\
    \midrule
   \textbf{ Full HIA}           &\textbf{0.92 $\pm$ 0.12}      \\
    w/o Hard selection          & 0.76 $\pm$ 0.06                \\
    w/o Template bank           & 0.82 $\pm$ 0.05                \\
    w/o Direct part pathway     & 0.76 $\pm$ 0.04                \\
    w/o Anatomical attention    & 0.83 $\pm$ 0.01                 \\
    w/o Adaptive weighted fusion & 0.89 $\pm$ 0.10       \\
    \bottomrule
  \end{tabular}
  \vspace{-0.2in}
\end{table}

\subsection{Ablation Study}

We conduct ablation studies on our system using the mean DSC of the large organs group, with the results presented in Table~\ref{tab:hia_ablation}.
From top to bottom in the table, we respectively replace hard selection with soft weighting, replace the template bank with linear layers, remove the direct part pathway, replace anatomical attention with direct mapping via linear layers, and use fixed weights (0.5/0.5) to replace adaptive weighted fusion. The ablation results, compared with our full model, are all degraded, which confirms that each component contributes irreplaceably.

All five ablations degrade the DSC relative to the full model, confirming that each component contributes to accurate inertial signal-to-anatomy reconstruction.
(1) Replacing the STE hard selection with soft weighting (w/o hard selection) blurs the discrete template assignment and weakens the shared anatomical prior. 
(2) Removing the template bank (w/o template bank) eliminates the learnable shape basis that regularizes inter-subject anatomy. 
(3) Dropping the direct part pathway (w/o direct path) attenuates the gradient signal to the part latents, causing partial latent collapse. 
(4) Removing anatomical attention (w/o anatomical attention) discards the global–part fusion and impairs organ-specific detail. 
(5) Finally, compared to manually setting fixed weight ratios for fusing the two positional signal inputs, adaptive weights enable the model to automatically learn the contribution of each position to overall reconstruction, thereby further improving reconstruction performance. Specifically, although initially set to 0.5, after training, the average proportions of P1 and P2 across all organs are approximately 0.3 and 0.7, respectively. This indicates that position P2 contributes more to the reconstruction of the entire cardiac structure, as shown in Fig.~\ref{fig:system_overview}, which is consistent with the observation that P2 is located closer to most cardiac structures.
    
\begin{table}[t]
  \centering
  \caption{Cross-subject 3D reconstruction (RHO).}
  \label{tab:cross}
  \begin{tabular}{lccc}
    \toprule
    \textbf{Organ} & \textbf{DSC $\uparrow$} & \textbf{ASD (mm) $\downarrow$} & \textbf{HD95 (mm) $\downarrow$} \\
    \midrule
    \multicolumn{4}{c}{\textit{Large Organ Group}} \\
    LA   & 0.60 $\pm$ 0.07 & 1.31 $\pm$ 0.29 & 2.67 $\pm$ 0.82 \\
    LV   & 0.61 $\pm$ 0.07 & 1.24 $\pm$ 0.35 & 2.71 $\pm$ 0.74 \\
    MYO  & 0.58 $\pm$ 0.09 & 1.46 $\pm$ 0.39 & 3.70 $\pm$ 1.01 \\
    RA   & 0.60 $\pm$ 0.06 & 1.17 $\pm$ 0.38 & 2.58 $\pm$ 0.79 \\
    RV   & 0.66 $\pm$ 0.06 & 0.96 $\pm$ 0.20 & 2.34 $\pm$ 0.63 \\
    \textbf{Mean} & \textbf{0.61 $\pm$ 0.07} & \textbf{1.23 $\pm$ 0.32} & \textbf{2.80 $\pm$ 0.80} \\
    \midrule
    \multicolumn{4}{c}{\textit{Small Organ Group}} \\
    RCC  & 0.53 $\pm$ 0.14 & 1.49 $\pm$ 0.52 & 3.85 $\pm$ 0.85 \\
    NCC  & 0.54 $\pm$ 0.12 & 1.40 $\pm$ 0.58 & 3.48 $\pm$ 0.91 \\
    LCC  & 0.57 $\pm$ 0.09 & 1.40 $\pm$ 0.62 & 3.42 $\pm$ 0.75 \\
    AML  & 0.55 $\pm$ 0.13 & 1.33 $\pm$ 0.48 & 3.65 $\pm$ 0.72 \\
    PML  & 0.56 $\pm$ 0.12 & 1.37 $\pm$ 0.55 & 3.35 $\pm$ 0.88 \\
    \textbf{Mean} & \textbf{0.55 $\pm$ 0.12} & \textbf{1.40 $\pm$ 0.55} & \textbf{3.55 $\pm$ 0.82} \\
    \bottomrule
  \end{tabular}
  \vspace{-0.2in}
\end{table}

\subsection{Cross-Subject Reconstruction Results}
\label{sec:data_scaling}
Furthermore, we analyze the effectiveness and potential of the system in reconstructing three-dimensional cardiac structures across users using inertial signals,
while also evaluating its performance in clinical disease validation under current conditions.

\subsubsection{Reconstruction Accuracy}
Table~\ref{tab:cross} presents the most challenging and practically relevant cross-subject setting (10-round RHO evaluation).
The large-organ mean DSC is 0.61, which is substantially below the non-cross-subject results (0.92), but far larger than the mean template (0.42), confirming that the model learns genuinely generalizable cross-subject mappings rather than simple memorization. The small organs follow the same trend.

\subsubsection{Data Scaling for Generalization}

The $\sim$25-percentage-point gap between cross-subject and non-cross-subject DSC raises a fundamental question: is this gap due to inherent methodological limitations, or to insufficient training data? 
To disambiguate these hypotheses, we designed a data scaling experiment: training subsets of 0, 20, 50, 100, and 160 cases were randomly sampled from the full training set, with identical training protocols and hyperparameters, each evaluated via cross-subject RHO.
As shown in Fig.~\ref{fig: Cross-subject performance}, we observe a clear and consistent improvement in DSC for both large- and small-organ groups as more subjects are incorporated. Note that the zero-subject setting does not represent no training, it uses the average template learned in Stage I, whereas a randomly initialized model yields performance close to zero.
This scaling trend suggests that the current cross-subject limitation is not purely intrinsic to the inertial signal-to-3D mapping, but is strongly influenced by data coverage. Previous work on acoustic-to-3D reconstruction has shown that acoustic signals can encode stable but subject-specific geometric information~\cite{oh2019speech2face, ye2023geneface, jin2024diffsound, pang2026vibraverse}, suggesting that such highly ill-posed inverse mappings can become learnable when sufficient paired data cover the underlying structural manifold. Our inertial signal-to-cardiac reconstruction exhibits a similar property: human hearts share a common anatomical topology while exhibiting substantial inter-subject variation. 
Consequently, our empirical scaling curve indicates substantial headroom for improvement with larger datasets, extrapolation of the observed trend suggests that a subject-scale dataset could potentially push cross-subject DSC over 0.8. Although such extrapolation should be interpreted cautiously, the results provide evidence that expanding paired inertial-CT data is a promising path toward high-accuracy cross-subject generalization.
At the same time, benefiting from the success of scaling laws in current large model technologies, we remain optimistic about such extrapolation.
Given the difficulty of acquiring synchronized clinical data, our  160-subject dataset establishes an important foundation for this scaling-driven direction.

\begin{figure}[t]
  \centering
  \includegraphics[width=\linewidth]{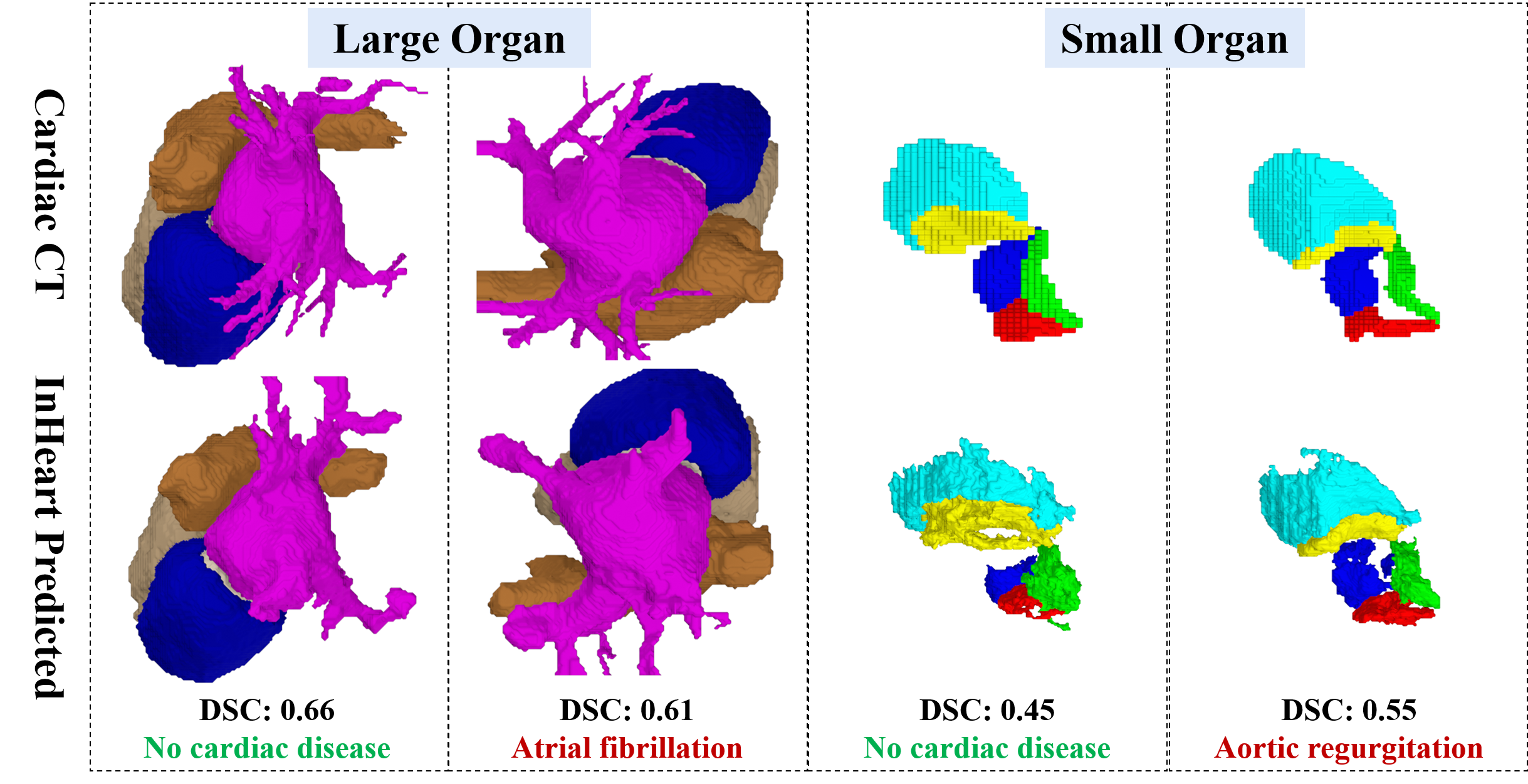}
\caption{Examples of reconstructed large and small organ groups, with colors consistent with Fig.~\ref{fig:CT_preprocessing}.}
  \label{fig: result show}
  \Description{result show}
  \vspace{-0.2in}
\end{figure}

\subsubsection{Representative Pathological Cases}

As shown in Fig.~\ref{fig: result show}, we compare reconstructed 3D cardiac structures with the corresponding CT ground truth for four held-out subjects, including two subjects with normal cardiac anatomy and two with cardiac diseases. All data are acquired at end-diastole, and none of these subjects participates in model training. The left two cases show the large organ reconstructions for a healthy subject and a patient with atrial fibrillation (AF). Consistent with the CT ground truth, the AF patient exhibits an enlarged left atrium (LA), and the reconstruction captures this major morphological difference. 
The right two cases show small organ reconstructions for a healthy subject and a patient with aortic regurgitation. At end-diastole, the aortic cusps (LCC, NCC, and RCC) are normally closed (Fig~\ref{fig:heartcycle}), whereas the pathological case exhibits incomplete closure. 
\sys{} captures this morphological difference, consistent with the corresponding CT ground truth.
Notably, our reconstruction also captures an opening tendency of the NCC and LCC, despite the substantially lower reconstruction accuracy for small structures. These qualitative results suggest that \sys{} can preserve clinically relevant morphological patterns even when voxel-level reconstruction remains imperfect, highlighting its potential as a low-cost tool for preliminary cardiac abnormality screening on commodity mobile devices.

\begin{figure*}[t]
    \centering
    \begin{minipage}[t]{0.19\textwidth}
        \centering
        \includegraphics[width=\textwidth]{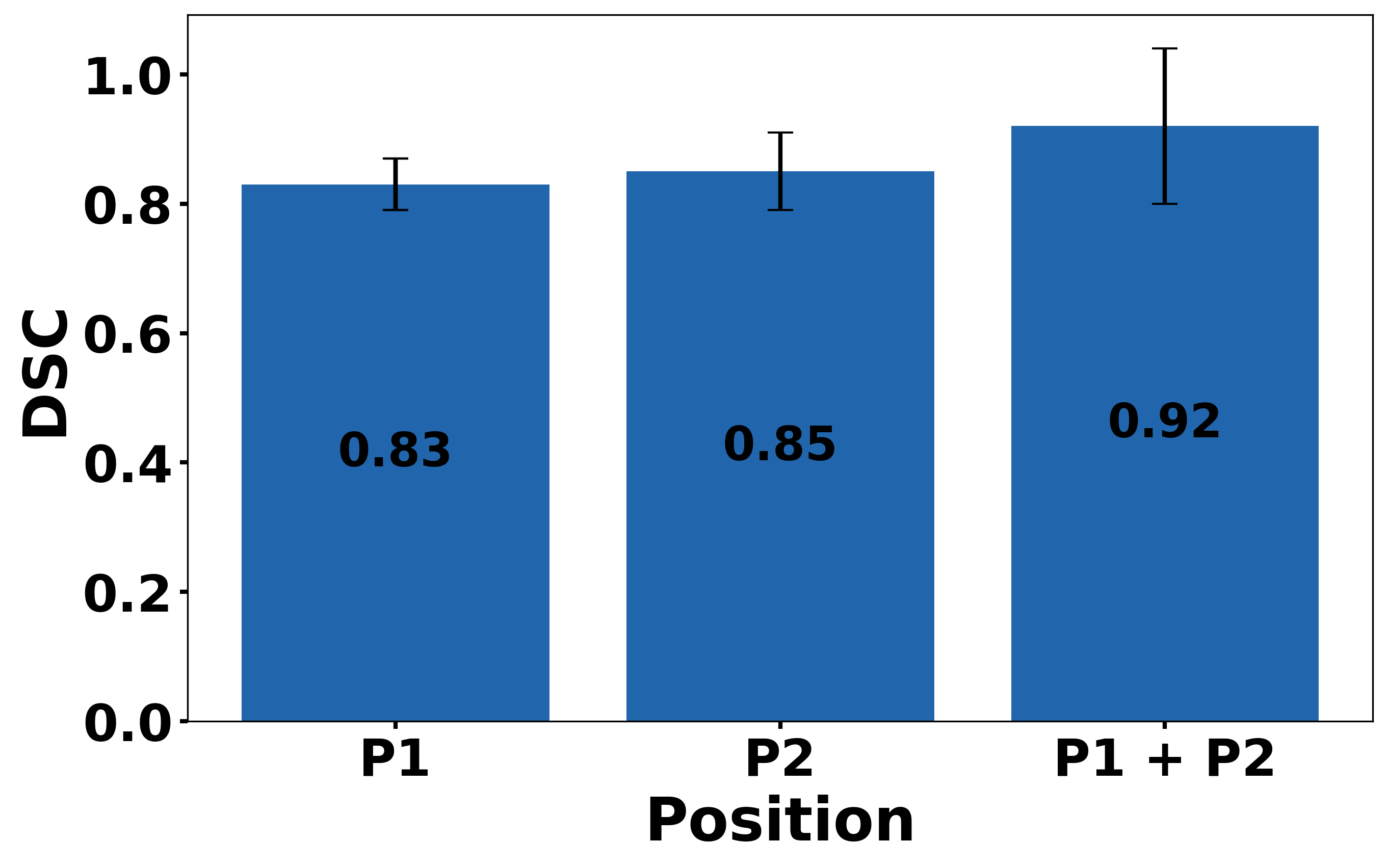}
        \caption{Results for different positions.}
        \label{fig: different position}
    \end{minipage}
    \hfill
    \begin{minipage}[t]{0.19\textwidth}
        \centering
        \includegraphics[width=\textwidth]{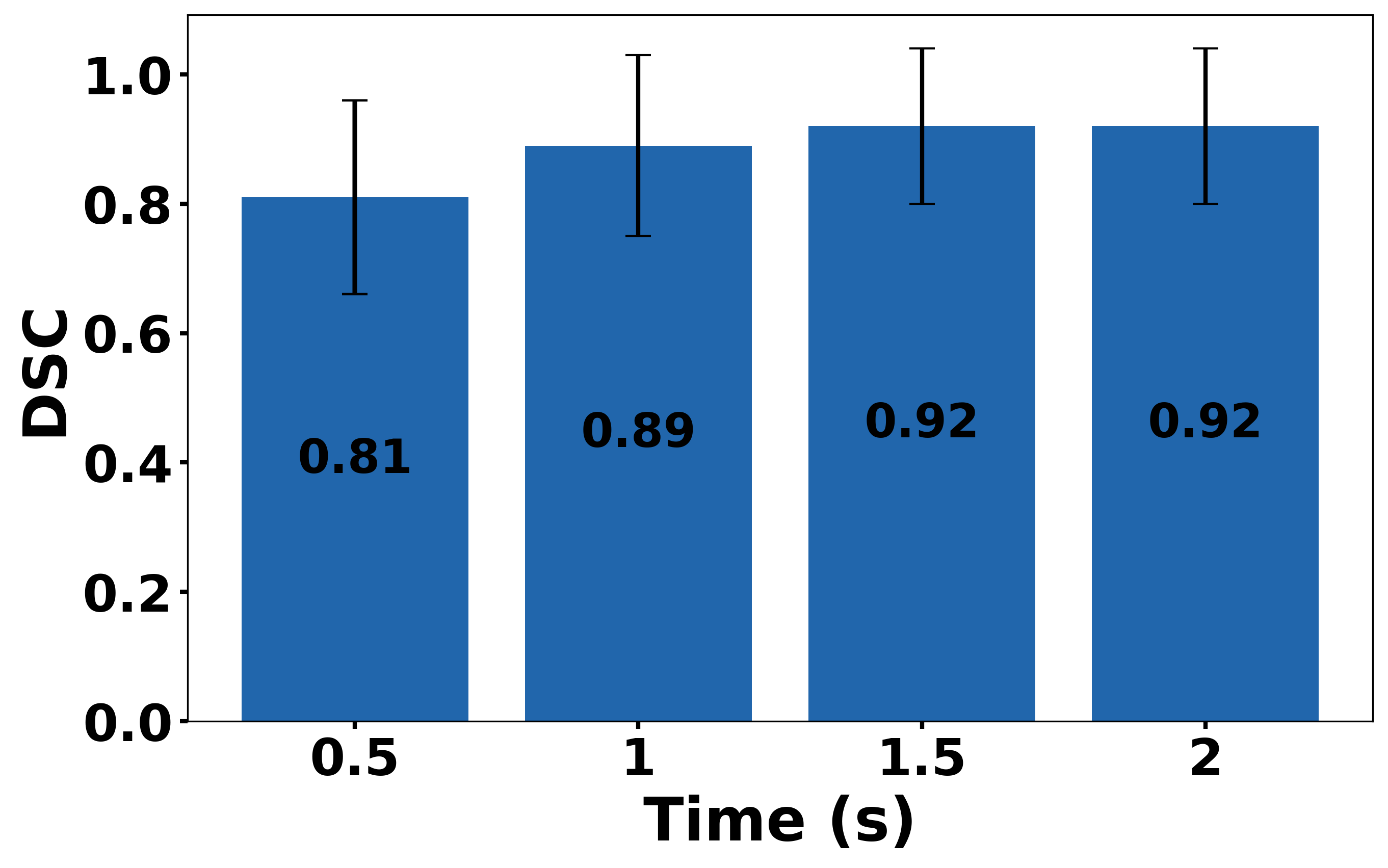}
        \caption{Results for different signal durations.}
        \label{fig: different time}
    \end{minipage}
    \hfill
    \begin{minipage}[t]{0.19\textwidth}
        \centering
        \includegraphics[width=\textwidth]{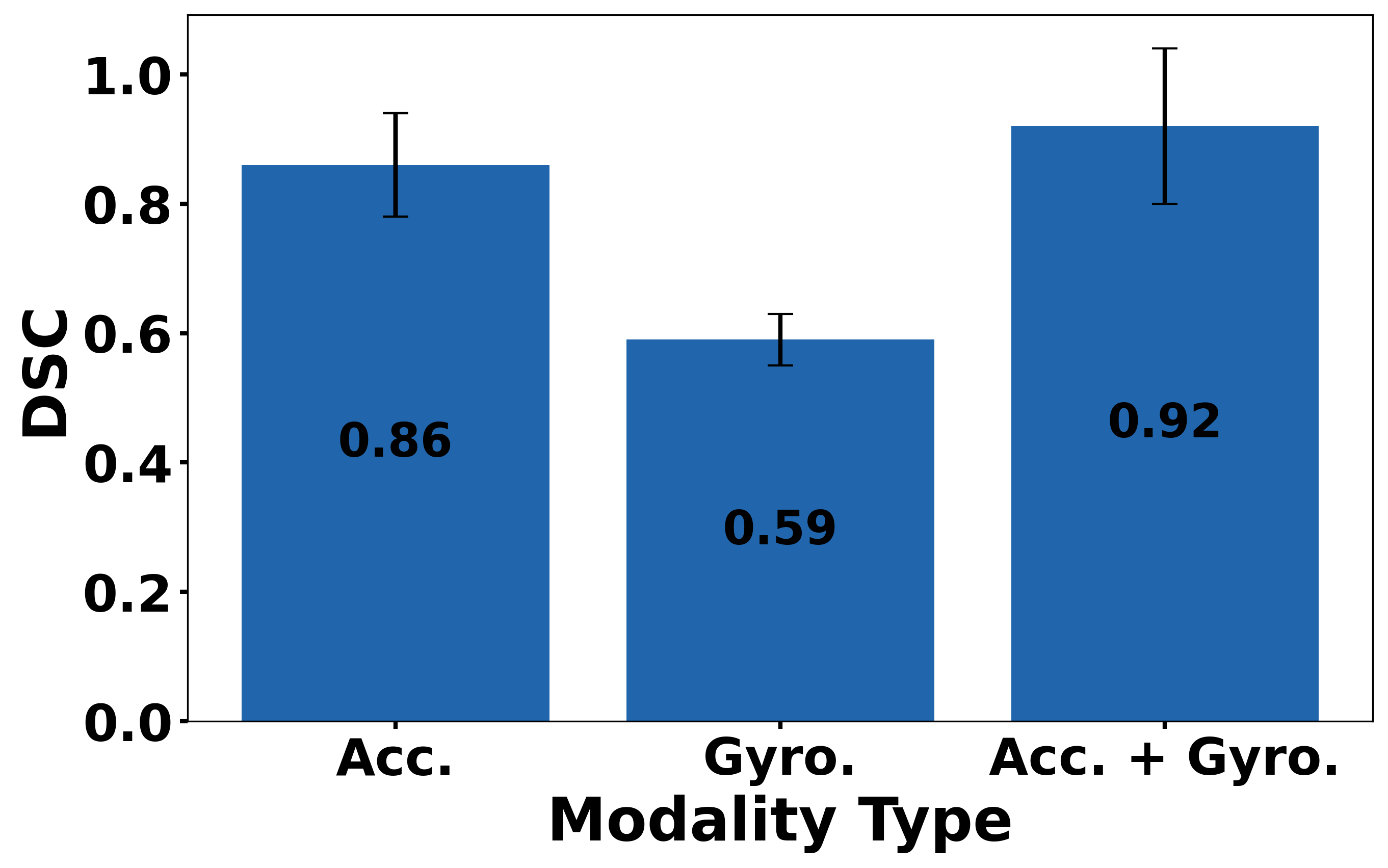}
        \caption{Results for different input modalities.}
        \label{fig: different modality}
    \end{minipage}
    \hfill
    \begin{minipage}[t]{0.19\textwidth}
        \centering
        \includegraphics[width=\textwidth]{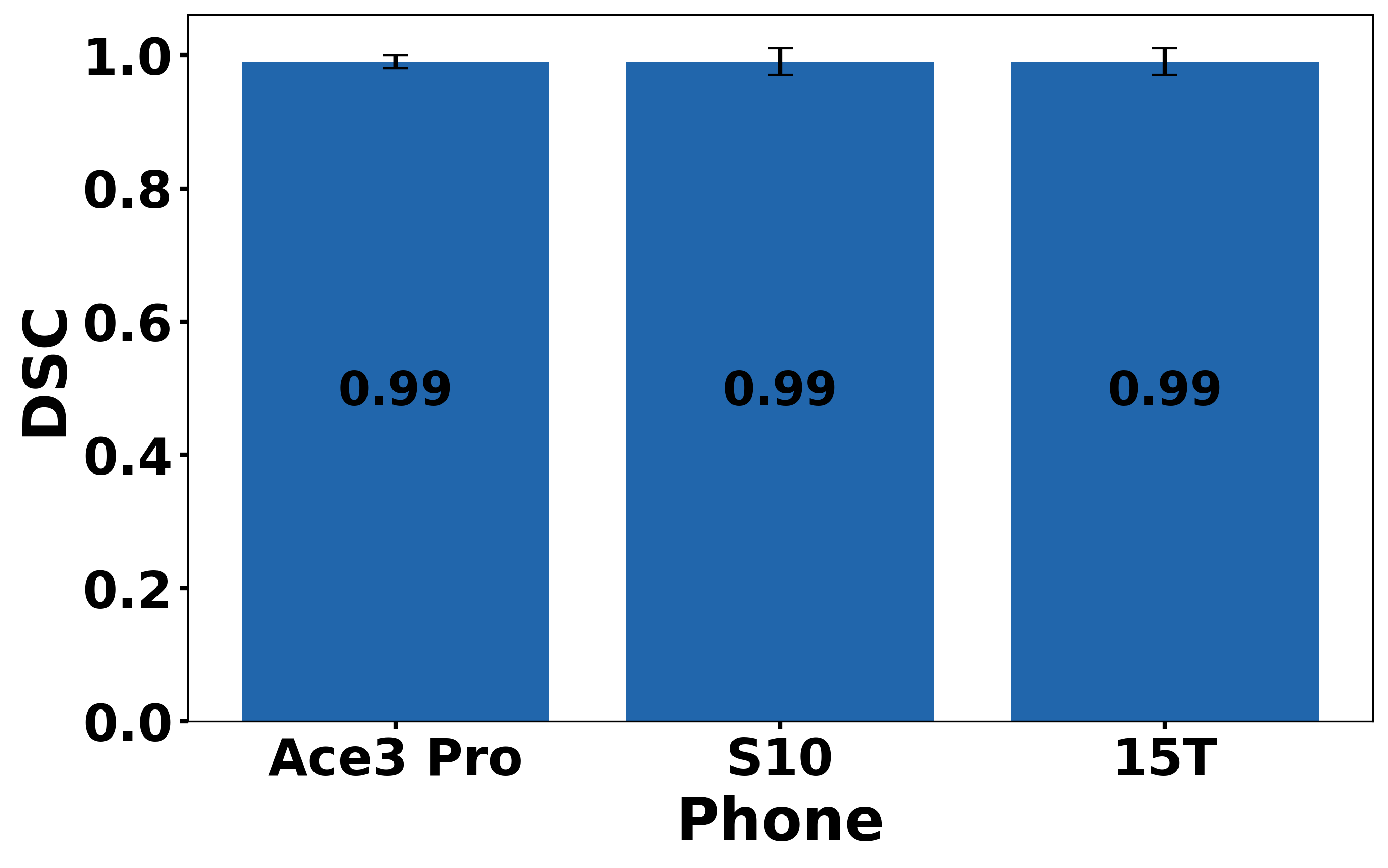}
        \caption{Results for different smartphone types.}
        \label{fig: different phone}
    \end{minipage}
    \hfill
    \begin{minipage}[t]{0.19\textwidth}
        \centering
        \includegraphics[width=\textwidth]{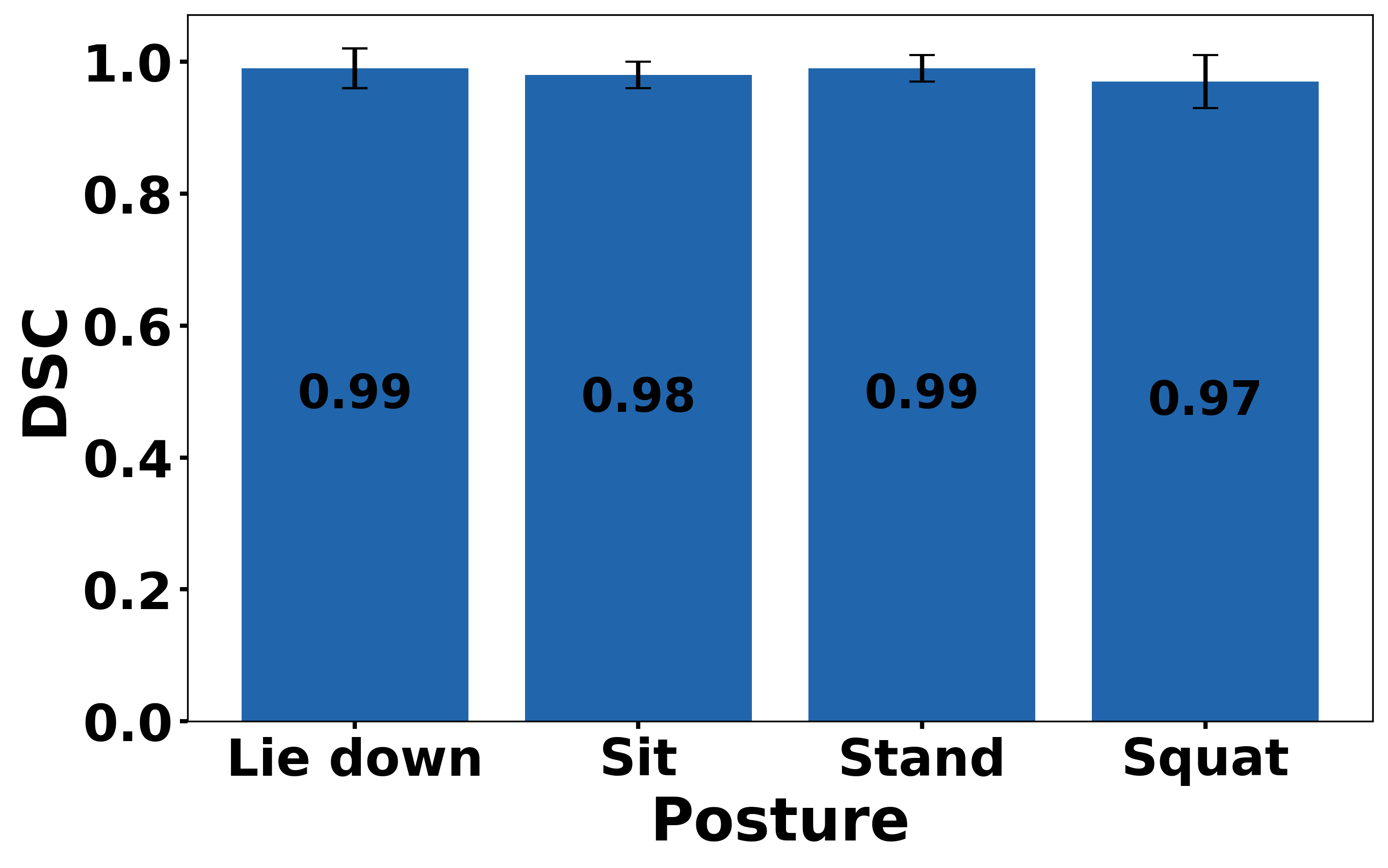}
        \caption{Results for different postures.}
        \label{fig: different posture}
    \end{minipage}
    \hfill
    \vspace{-0.2in}
\end{figure*}

\vspace{-0.1in}
\subsection{System Robustness}

For convenience and brevity, we present the DSC results of non-cross-subject large organs to demonstrate the impact of different influencing factors on our system.

\subsubsection{Impact of Acquisition Position}
As shown in Fig.~\ref{fig: different position}, compares performance across different position combinations. P2 alone (0.85 $\pm$ 0.06) outperforms P1 alone (0.83 $\pm$ 0.04), quantitatively validating the hypothesis that apical signals carry richer chamber vibration information.
The full model's improvement over P2 alone exceeds P2's improvement over P1, indicating complementary rather than merely additive information. 

\subsubsection{Impact of Signal Duration}

As shown in Fig.~\ref{fig: different time}, the latent reconstruction error as a function of inertial signal duration from 0.5 to 2 seconds.
The error decreases monotonically with duration, but remains basically unchanged after 1.5 s. At 1.5 s, the signal spans 1--2 complete cardiac cycles (at 60--100 bpm), encompassing at least one full S1--S2 complex and one complete opening/closing cycle of all four valves. For practical deployment, we recommend 1.5 s acquisition.

\subsubsection{Impact of Sensor Modality}

As shown in Fig~\ref{fig: different modality}, accelerometer (Acc.) alone (0.86 $\pm$ 0.08) significantly outperforms gyroscope (Gyro.) alone (0.59 $\pm$ 0.04). Accelerometer sensing (linear acceleration, m/s$^2$) is directly linked to the mechanical essence of cardiac pulsation (myocardial contraction generating thrust), while gyroscope sensing (angular velocity) captures torsional motion from helical myocardial fiber orientation. The two modalities provide complementary information: fusion yields a 6-point DSC gain over accelerometer alone.

\subsubsection{Impact of Smartphone Type}
To evaluate device generalizability, we deploy \sys{} on three smartphones (Section \ref{sec: dataset setup}). We collect inertial signals from the same subjects using different devices, feed them into the system independently, and compare the reconstructed 3D cardiac structures. As shown in Fig.~\ref{fig: different phone}, the average DSC between reconstructions from different devices exceeds 0.99 across subjects, despite differences in sensor hardware and sampling rates. This result demonstrates that \sys{} is robust to device heterogeneity and can operate on commodity smartphones without dedicated sensing hardware.

\subsubsection{Impact of Posture}
Our hospital dataset is primarily collected in the supine posture, whereas users may adopt different postures in real-world scenarios. We therefore collect additional data from the same subjects in standing, sitting, squatting, and lying-down postures and compare the resulting 3D reconstructions. As shown in Fig.~\ref{fig: different posture}, the DSC across all posture pairs remains above 0.99, indicating that \sys{} is robust to posture variations. This robustness is attributed to our inertial signal preprocessing and orientation normalization, which reduce signal variations caused by changes in body and device orientation.

\begin{figure}[h]
 \vspace{-0.1in}
  \centering
  \includegraphics[width=\linewidth]{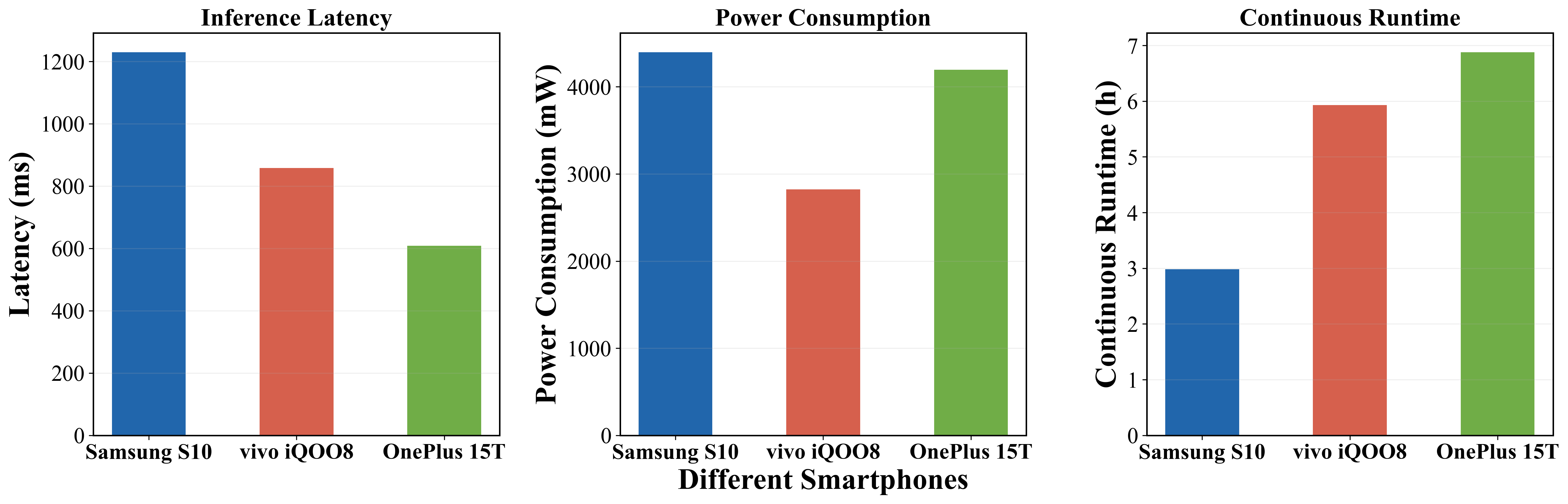}
  \caption{The results of inference latency, power consumption and continuous runtime in edge deployment.}
  \label{fig: edge deployment}
  \Description{edge deployment}
  \vspace{-0.2in}
\end{figure}

\subsection{Edge Deployment}
\sys{} supports fully on-device inference, enabling portable cardiac reconstruction without external computing infrastructure.
We deploy the system on the smartphones S10 (2019), vivo iQOO8 (2021), and 15T (2026), and measure inference latency, power consumption, and continuous runtime over 100 input samples. As shown in Fig.~\ref{fig: edge deployment}, even on the relatively old Samsung S10, inference latency remains around 1~s per sample, which is suitable for mobile health monitoring. Continuous-inference tests achieve 3--7~h of runtime across devices, in practical use, where inference is performed only once after a short sensing procedure, the actual energy consumption is substantially lower. 
Moreover, all sensing data are processed locally without uploading raw inertial signals to the cloud, reducing exposure of sensitive physiological data and strengthening user privacy.

\vspace{-0.1in}
\section{LIMITATIONS AND DISCUSSION}
As the first study to explore 1D inertial-signal-to-3D cardiac reconstruction, \sys{} provides several initial insights into this new sensing paradigm. Our results show that cardiac inertial signals contain subject-specific structural information, while complementary sensing positions and hierarchical structural representations substantially improve reconstruction. More importantly, the observed scaling trend indicates that cross-subject reconstruction is strongly correlated with training-set size, suggesting considerable headroom beyond the current performance.

Despite these promising results, several limitations remain. First, cross-subject performance is still substantially lower than non-cross-subject reconstruction, primarily due to the limited scale and diversity of paired CT-inertial signal data. Larger multi-center datasets covering broader populations and cardiac conditions are needed to improve generalization. 
Second, small structures, particularly valves, remain challenging; exploiting inter-organ anatomical dependencies and additional sensing positions may provide stronger structural constraints. 
Finally, our evaluation covers several natural daily postures, including lying down, sitting, standing, and squatting, but robustness to larger body movements such as walking, as well as broader validation under
unconstrained real-world conditions and across more diverse cardiac disease types, remains to be explored.

\vspace{-0.1in}
\section{CONCLUSION}

We present \sys{}, to our knowledge the first mobile system for reconstructing 3D cardiac structures from smartphone inertial signals. 
We introduce a HIA and a dual-stream encoder with adaptive position-weighted fusion for cross-modal reconstruction. 
On 160 paired CT-inertial cases, \sys{} achieves DSCs of 0.92 and 0.61 in non-cross-subject and cross-subject settings, respectively. The observed scaling trend further suggests that data scale is the primary bottleneck, highlighting the potential for scalable, radiation-free, and accessible mobile cardiac imaging.

\bibliographystyle{ACM-Reference-Format}
\bibliography{ref}

\end{document}